\pdfoutput=1
\documentclass{article}

\usepackage{microtype}
\usepackage{graphicx}
\usepackage{xcolor}
\usepackage{booktabs}
\usepackage{array}
\usepackage{listings}
\lstdefinestyle{code}{language=Python,basicstyle=\ttfamily\scriptsize,columns=fullflexible,keepspaces=true,showstringspaces=false,upquote=false,frame=none,xleftmargin=0pt}
\usepackage{amsmath,amssymb,amsthm}
\usepackage{tikz}
\usepackage{hyperref}
\usepackage{refcount}
\newcommand{\sysname}{Copula}
\newcommand{\figdir}{figures}
\definecolor{cours}{HTML}{0072B2}
\colorlet{tours}{cours!18!white}
\definecolor{cfresh}{HTML}{7A7A7A}
\colorlet{tfresh}{cfresh!18!white}
\definecolor{ccollapse}{HTML}{D55E00}
\colorlet{tcollapse}{ccollapse!18!white}
\definecolor{ccachesaver}{HTML}{009E73}
\colorlet{tcachesaver}{ccachesaver!18!white}
\definecolor{calt1}{HTML}{E69F00}
\colorlet{talt1}{calt1!18!white}
\definecolor{calt2}{HTML}{CC79A7}
\colorlet{talt2}{calt2!18!white}
\definecolor{cink}{HTML}{222222}
\colorlet{tink}{cink!18!white}
\definecolor{crule}{HTML}{BBBBBB}
\colorlet{trule}{crule!18!white}
\providecommand{\sysname}{Copula}

\usetikzlibrary{arrows.meta,positioning,fit,backgrounds,calc,shapes.geometric}
\tikzset{
  fig/.style={font=\footnotesize, line width=0.5pt, draw=cink, text=cink,
              >={Stealth[length=4pt,width=3pt]}, node distance=4mm and 6mm},
  llm/.style={draw=cink, rounded corners=3pt, minimum height=5.5mm, minimum width=13mm,
              inner sep=2pt, align=center},
  code/.style={draw=cink, minimum height=5.5mm, minimum width=13mm, inner sep=2pt,
               align=center},
  rnd/.style={code, double, double distance=0.8pt},
  store/.style={draw=cink, cylinder, shape border rotate=90, aspect=0.25,
                minimum height=7mm, minimum width=10mm, align=center},
  sample/.style={circle, inner sep=0pt, minimum size=4.2mm, font=\scriptsize, draw=c#1,
                 fill=t#1, text=cink},
  paid/.style={sample=fresh, dashed}, reused/.style={sample=ours}, collapsed/.style={sample=collapse},
  hit/.style={fill=tours}, miss/.style={fill=tfresh, dashed},
  flow/.style={->, draw=cink}, reuse/.style={->, draw=cours, dashed},
  group/.style={draw=cink!60, dashed, rounded corners=2pt, inner sep=2.5pt},
  note/.style={font=\scriptsize, text=cink!80, align=center},
  panel/.style={font=\footnotesize\bfseries, anchor=north west},
  box/.style={draw=cink, inner sep=2pt, align=center},
  stepno/.style={circle, draw=cink, fill=white, inner sep=0pt, minimum size=3.3mm,
               font=\scriptsize},
  closure/.style={fill=tfresh!55, draw=cfresh!70, dashed, rounded corners=3pt, inner sep=2pt},
}

\graphicspath{{\figdir/out/}}
\theoremstyle{plain}
\newtheorem{proposition}{Proposition}
\newtheorem{lemma}{Lemma}

\usepackage{preprint}
\preprinttitlerunning{Copula}

\begin{document}

\twocolumn[
\preprinttitle{Copula: Sound Sharing of Stochastic Nodes Across Runs of Agentic Systems}

\begin{preprintauthorlist}
\preprintcorrespondingauthor{Bowen Sun}{sunbowen0728@gmail.com}
\preprintauthor{Bowen Sun}{aff1}
\preprintauthor{Haizhong Zheng}{aff2}
\preprintauthor{Beidi Chen}{aff2}
\preprintauthor{Chaowei Xiao}{aff1}
\end{preprintauthorlist}

\preprintaffiliation{aff1}{Johns Hopkins University}
\preprintaffiliation{aff2}{Carnegie Mellon University}

\vskip 0.3in

\begin{abstract}
Agentic systems chain model and non-model calls, and are rerun after edits, as replicates and comparisons, concurrently and after crashes. We model a run as a DAG whose nodes are these calls. Because runs repeat, nodes meet the same inputs again, and caching could save their tokens, compute and time. But many nodes are random, and storing one output per input turns repeated calls into copies, while voting and replicates need them independent. Recent LLM caches therefore number repeated calls: the $k$-th identical call within a run reads the $k$-th stored sample, drawn only if missing. Repeated calls stay independent, but a replicate meant to be averaged rereads earlier runs' samples instead of drawing fresh ones. They also number only model calls, so a random non-model call upstream changes every downstream request, and costly ones, such as code execution, web APIs and simulators, rerun. Key observation: sharing a node's sample never changes the distribution any one run sees, only the correlation between runs. Whether runs share is thus an experimental-design choice set by how outputs are used: sharing is a pure saving for a run whose output is not combined with other runs', usually lowers the variance of the difference between compared runs, such as an edit and its base, and raises the variance of the mean of replicates. Based on this principle, Copula supports making full use of the cache to reduce computations and allowing the variance of nodes to adapt to the purpose of their running results. Replicated A/B tests reach the precision of independent runs at 0.51--0.59 of the CPU and tokens; prompt optimizers keep held-out quality equivalent at 0.42--0.69 of the task model's GPU cost. Synthetic-data pipeline edits cost 0.39--0.49 of a full rerun's tokens and return $2.8\times$ sooner; a code-repair agent's edits cost 0.34 of the tokens and 0.39 of the sandbox CPU; no quality loss is significant.
\end{abstract}
]

\printAffiliationsAndNotice{}

\section{Introduction}
\label{sec:intro}

Agentic systems chain model calls with non-model calls. Some of these are random, such as sampling few-shot examples or generating test inputs; many are slow or expensive, such as sandboxed code execution, retrieval, paid APIs and simulators. Such a system is rarely run once: developers, prompt optimizers~\citep{agrawal2026gepa,pryzant2023protegi} and coding agents rerun it after every edit, teams replicate and compare runs, and jobs run concurrently and resume after crashes. Much of this work was already paid for, in tokens, compute and time: in the optimization runs we study, 42--65\% of the completion tokens answer requests made earlier in the same run (\S\ref{sec:bg-reruns}). We model a run as a DAG whose nodes are these calls (\S\ref{sec:model}), so repeated work is a node meeting inputs it has met before.

\begin{figure}[!t]
\centering
\begin{tikzpicture}[fig, x=1mm, y=1mm]
  \def\xb{25}\def\xe{40}\def\xr{56}\def\xp{69}
  \def\ya{-8}\def\yb{-16.5}\def\yc{-26.5}
  \node[font=\footnotesize] at (\xb,0) {Base};
  \node[font=\footnotesize, align=center] at (\xe,0) {Edit};
  \node[font=\footnotesize, align=center] at (\xr,0) {Replicate};
  \node[font=\footnotesize] at (\xp,0) {Paid};
  \node[note] at (\xe,-3.3) {compared};
  \node[note] at (\xr,-3.3) {averaged};
  \node[anchor=east, align=right, font=\footnotesize] at (16,\ya) {(a) Resample};
  \node[anchor=east, align=right, font=\footnotesize] at (16,\yb) {(b) Stored\\[-1pt]sample};
  \node[anchor=east, align=right, font=\footnotesize] at (16,\yc) {(c) Numbered,\\[-1pt]grouped};
  \foreach \x/\i/\k in {\xb/1/2, \xe/3/4, \xr/5/6} {
    \node[paid] at (\x-2.7,\ya) {$s_{\i}$};
    \node[paid] at (\x+2.7,\ya) {$s_{\k}$};
  }
  \node[font=\footnotesize\bfseries] at (\xp,\ya) {6};
  \node[paid] at (\xb-2.7,\yb) {$s_1$};
  \node[collapsed] at (\xb+2.7,\yb) {$s_1$};
  \foreach \x in {\xe, \xr} {
    \node[collapsed] at (\x-2.7,\yb) {$s_1$};
    \node[collapsed] at (\x+2.7,\yb) {$s_1$};
  }
  \node[font=\footnotesize\bfseries] at (\xp,\yb) {1};
  \node[paid] (b1) at (\xb-2.7,\yc) {$s_1$};
  \node[paid] (b2) at (\xb+2.7,\yc) {$s_2$};
  \node[reused] (e1) at (\xe-2.7,\yc) {$s_1$};
  \node[reused] (e2) at (\xe+2.7,\yc) {$s_2$};
  \node[paid] (r1) at (\xr-2.7,\yc) {$s_3$};
  \node[paid] (r2) at (\xr+2.7,\yc) {$s_4$};
  \draw[reuse] (b2.north east) to[bend left=35] (e1.north west);
  \node[font=\footnotesize\bfseries] at (\xp,\yc) {4};
  \begin{scope}[on background layer]
    \node[group, fit=(b1)(e2), inner xsep=2.2pt, inner ysep=3.2pt] (g) {};
    \node[group, fit=(r1)(r2), inner xsep=2.2pt, inner ysep=3.2pt] (g2) {};
  \end{scope}
  \node[note, anchor=north west, inner sep=0.5pt] at ($(g.south west)+(0,-0.3)$) {group $g$};
  \node[note, anchor=north west, inner sep=0.5pt] at ($(g2.south west)+(0,-0.3)$) {group $g'$};
\end{tikzpicture}
\caption{A test generator called twice for one problem in a base run, an edit to be compared with it, and a replicate to be averaged with it. $s_i$ is the $i$-th sample generated for this request; dashed circles are generated and paid for, filled ones are read from the store. (a)~Resampling pays for every call and leaves the comparison unpaired. (b)~Returning the stored sample pays once but makes the batches, and the replicate, copies. (c)~Numbering repeats, so that the $k$-th identical call within a run reads the $k$-th stored sample and draws it only if missing, and grouping runs by use, so that runs in one group read the same samples, pays four times: repeats stay distinct, the edit shares the base's tests, and the replicate draws its own. Counts are illustrative.}
\label{fig:three-behaviours}
\end{figure}
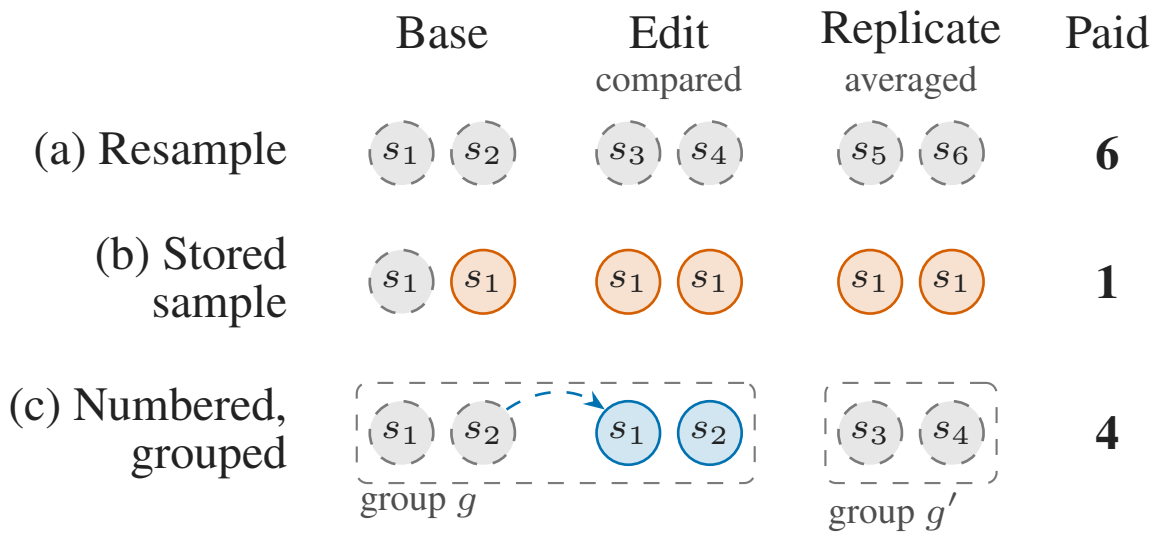

The natural remedy is to cache, and for deterministic nodes it is mature: build systems, incremental computation and workflow serving store each node's output under the node and its inputs~\citep{mokhov2018build,hammer2014adapton,wadlom2026helium}, durable execution replays recorded outputs when an execution resumes~\citep{temporal_durable_execution}, and agent systems re-execute only what an edit affects~\citep{yu2026shepherd,wei2026inheritmas,xie2026incr}. All of them assume that a node is a function of its inputs; many of an agent's most expensive nodes are not.

Consider a random node that meets the same inputs again, such as a test generator called twice for one problem (Figure~\ref{fig:three-behaviours}). Paying for every call, as durable execution does when a call repeats, forgoes the saving. Returning the one stored sample, as caches keyed by request content do, including DSPy's default cache~\citep{khattab2024dspy}, turns repeats that the program needs independent into copies: votes become one vote, a retry returns the same failure, and a replicate becomes a replay.

Recent LLM caches number repeats instead. Cache Saver~\citep{potamitis2025cachesaver} and Mnimi~\citep{dai2026mnimi} keep a list of samples for each model request: the $k$-th identical request within a run reads the $k$-th sample, drawn only if missing. Repeats within a run thus stay independent, and a new run, which reads the list from the start, pays only for samples beyond those stored. We adopt this rule from them; three needs remain unmet (\S\ref{sec:bg-gaps}). \textbf{Fresh samples for replicates.} A replicate meant to be averaged rereads earlier runs' samples unless the user moves it to a separate cache, and nothing tells the user when sharing helps. \textbf{Non-model nodes.} Only model calls are numbered, so a random non-model node upstream changes every downstream request, and costly non-model nodes rerun. \textbf{Runs across processes.} A run's position in each list lives in process memory, so a run resumed after a crash or split across processes reads the same samples twice, and concurrent processes that need the same sample each generate it.

Our starting point is an observation: \emph{sharing a sample never changes the distribution that any single run sees; it changes only the correlation between runs.} Two consequences follow (\S\ref{sec:insight}). First, numbered reuse is sound for any random node, model or not: each run's outputs are distributed as under fresh sampling, provided that what a run reads never depends on the value of a sample it has not read (Proposition~\ref{prop:soundness}). Second, whether runs share is an experimental-design decision, set by how their outputs are used. Sharing is a pure saving for an output not combined with other runs'; it lowers the variance of the difference between compared runs, such as an edit and its base, when their outputs are positively correlated, as with common random numbers~\citep{glasserman1992crn}; and it raises the variance of the mean of replicates. By default, compared runs therefore share a \emph{group}, a set of runs that read the same samples, and replicates get separate groups; the program names each run's group.

We therefore number every node, model or not, and group runs by use (\S\ref{sec:design}). Each node declares whether it is random and whether it is cached, which extends soundness to non-model nodes. Our runtime, \sysname{},\footnote{\url{https://github.com/Bowen-Sun-0728/Copula}} is named after copulas, which keep each variable's distribution and set only their dependence. It intercepts existing agent code, keeps each run's numbering across processes, restarts and machines, and runs each sample and each cached non-model call once even when several processes request it at once (single flight). These mechanisms have precedents in workflow engines~\citep{prefect_caching,flyte_caching,temporal_durable_execution}; their combination with numbered reuse is new.

We evaluate \sysname{} on a synthetic-data pipeline, two prompt optimizers and a code-repair agent with a sandbox (\S\ref{sec:eval}). Differential testing against a reference model of the semantics found no violation in 5,000 random programs with crashes. Replicated A/B tests of the agent reach the precision of independent runs at 0.51 of the sandbox CPU and 0.59 of the tokens that independent runs need; prompt optimizers keep held-out quality equivalent at 0.42--0.69 of the task model's GPU cost. Edits to the pipeline and the agent cost 0.34--0.49 of the tokens of a rerun from scratch; pipeline edits return results 2.8$\times$ sooner, and the agent's use 0.39 of the sandbox CPU. No quality loss is significant. Configured to share as our groups do, Cache Saver matches \sysname{} on model calls within one process; across machines it lost three of four jobs and, even with a lock, gave concurrent workers the same samples. Savings track how much of a run repeats earlier work (\S\ref{sec:q4}, \S\ref{sec:limits}).

Our contributions are:
\begin{itemize}\setlength{\itemsep}{1pt}\setlength{\parsep}{0pt}\setlength{\topsep}{2pt}
\item \textbf{Sound sharing of stochastic nodes} (\S\ref{sec:insight}): soundness of numbered reuse for any random node, and a covariance identity that tells when runs should share.
\item \textbf{A unified node model} (\S\ref{sec:model}, \S\ref{sec:static}): model and non-model nodes that declare randomness and caching, with exact replay and forecasts for declared graphs.
\item \textbf{The \sysname{} runtime and its evaluation} (\S\S\ref{sec:groups}--\ref{sec:eval}): numbering kept across processes and machines, and single flight, measured against Cache Saver.
\end{itemize}

\section{Background and Motivation}
\label{sec:background}

\subsection{Reruns and What They Repeat}
\label{sec:bg-reruns}

\paragraph{A running example.} We use a code-repair agent throughout. For each MBPP problem~\citep{austin2021mbpp}, it starts four independent attempts. In each, a model writes a solution; a test generator draws random inputs in batches of ten until 50 are valid; a sandbox runs the candidate and a reference solution on them; and on a mismatch the model repairs its code from the failing input, for up to three turns. The attempt passing the most tests is selected and judged by MBPP's three assertions. Model calls and test generation are random; sandbox execution is deterministic and costly: a run over 322 problems generates about 670k tokens and spends about 1,700 CPU-seconds in sandboxes. Random nodes repeat even within one run: the four attempts send identical first requests, and the generator is called with the same arguments for successive batches; these repeats must be independent.

\paragraph{Reruns and repeated work.} A developer edits the agent's repair prompt, turn limit or attempts and reruns it, or compares two prompts over replicated runs. Our other workloads rerun too: GEPA~\citep{agrawal2026gepa} and ProTeGi~\citep{pryzant2023protegi} evaluate long sequences of edited programs on the same examples, and developers iterate on a synthetic-data pipeline (\S\ref{sec:bg-random}). A call is \emph{repeated work} if an earlier program or run already executed the same request, the same node with the same inputs, model and sampling parameters, as the same $k$-th identical call of its run; it is what reuse can save. It was 42\% and 65\% of the completion tokens of GEPA and ProTeGi runs, and at least 51--66\% of the tokens and 61\% of the sandbox CPU of reruns after edits to the pipeline and the agent (Table~\ref{tab:repeats} in Appendix~\ref{app:res-bg}). It sits in individual nodes: re-evaluating an identical program accounts for only 0.5\% and 3.1\% of the optimizers' tokens, and nearly all the rest of the repeated work is requests that an edited program sends unchanged from nodes the edit did not touch, so reuse must work node by node.

\subsection{A Random Node Met Again}
\label{sec:bg-random}

A node is \emph{random} if running it again on identical inputs may return a different output, like a model call at a positive temperature, few-shot sampling or a test generator. Programs rely on its \emph{repeats}, calls with identical inputs, being independent: self-consistency votes~\citep{wang2023selfconsistency}, the pipeline's four solutions, the agent's four attempts, and replicated experiments. A system that reuses work must choose, for every repeat, between returning the stored sample and paying again (Figure~\ref{fig:three-behaviours}).

\paragraph{Returning the stored sample.} The cache answers repeats without telling the program, as DSPy's default cache~\citep{khattab2024dspy} did for 34.2\% of GEPA's model calls on HoVer (Appendix~\ref{app:res-bg}). Where repeats are votes, this makes a run cheap and wrong. Our synthetic-data pipeline generates MATH-style problems~\citep{hendrycks2021math} with a 9B model, solves each four times with a 1.5B model, labels it by majority, and keeps problems whose votes agree and whose judge score is high. With a cache keyed by request but without occurrence numbers, only 25.0\% of the problems were distinct, against 96.7\% with independent repeats; vote agreement rose from 0.777 to 1.000, so the agreement filter stopped filtering, and the labels' agreement with greedy reference answers of the 9B model fell from 0.865 to 0.779, at a tenth of the tokens.

\paragraph{Paying again.} Drawing every repeat afresh keeps repeats independent but forgoes the saving, and a random node upstream turns unchanged work into new work: with random few-shot sampling added before the pipeline's generation step, edits to later steps still cost 0.93--0.96 of a run from an empty cache, because every generation request changed. Durable execution pays again by design, replaying a result only within the execution that recorded it~\citep{temporal_durable_execution}, and Temporal retired a cross-run cache for agents that had collapsed repeats~\citep{temporal2026deepagents}.

\subsection{Where Existing Solutions Fall Short}
\label{sec:bg-gaps}

\begin{table}[t]
\centering
\footnotesize
\caption{How systems treat a node met again: R, resample (pay again); C, collapse (return the one stored sample); N, numbered (the $k$-th occurrence in a run reads the $k$-th sample). \emph{Nodes}: which nodes are reused; det.: correct only for deterministic ones. \emph{Run state}: where a run's position in a list of samples is kept. \emph{Once}: whether identical calls from concurrent processes execute once. \emph{Sharing}: what decides whether two runs share: equal keys, a fork point, a scope the user picks, or use. n/d: not described. Table~\ref{tab:prior-full} in Appendix~\ref{app:prior} gives qualifications, sources and evidence; Table~\ref{tab:systems} measures several of them.}
\label{tab:prior}
\vskip 0.05in
\setlength{\tabcolsep}{1.8pt}
\begin{tabular}{@{}llllll@{}}
\toprule
System & Met again & Nodes & Run state & Once & Sharing \\
\midrule
Prefect, Flyte & C or R & det. & --- & opt-in & key \\
Helium & R & det. & --- & batch & key \\
FlowMesh & C & det. & --- & yes & key \\
Temporal, DBOS & R & any & execution & no & fork \\
Shepherd & C & det. & --- & n/d & key \\
Inherit-MAS & C & det. & --- & n/d & key \\
Incr & R or C & det. & --- & n/d & key \\
DSPy & C & model & --- & no & key \\
AG2 & C & model & --- & no & scope \\
Cache Saver & N & model & memory & no & scope \\
Mnimi & N & model & memory & no & scope \\
\textbf{\sysname{}} & \textbf{N} & \textbf{declared} & \textbf{store} & \textbf{yes} & \textbf{use} \\
\bottomrule
\end{tabular}
\end{table}

\paragraph{Reuse of deterministic nodes.} Most systems in Table~\ref{tab:prior} store one value per node and inputs (\S\ref{sec:related}). For random nodes they keep one value, restrict themselves to greedy decoding, or switch reuse off, which saves nothing on our pipeline, where every deterministic node lies downstream of a random one (simulated; Appendix~\ref{app:res-bg}).

\paragraph{Numbered reuse.} Numbering repeats~\citep{potamitis2025cachesaver,dai2026mnimi} avoids both behaviours within a run but leaves three gaps, shown by running Cache Saver and reading Mnimi's source. \emph{Sharing is fixed by the tool, not chosen by use.} Cache Saver shares across runs whenever it can and confirms safety by checking that means do not move~\citep{potamitis2025cachesaver}. A replicated pair of the code-repair agent, with tests seeded per pair and a memoized sandbox, rerun against an existing cache made no model request and no sandbox execution and reproduced all 322 results, so a replicated A/B test over such copies reports a confidence interval of zero width. \emph{Only model calls are numbered.} A random non-model node upstream changes every downstream request, as the few-shot sampling above does, and costly non-model nodes are not covered: a generic memoizer for the sandbox misses whenever tests are drawn afresh, and a fixed seed gives all runs one test set (Table~\ref{tab:systems}). \emph{Numbering lives in process memory.} Which sample a run reads next is a counter in Cache Saver's client object and an iterator in Mnimi. Two client objects on one namespace, Cache Saver's counterpart of a run, read the same samples, a second process on the default namespace replayed the first, and Mnimi's iterators restart at zero in a new process, so a new process cannot tell a new run from a resumed one.

Keeping every run's outputs distributed as under fresh sampling while letting the user choose whether runs share seems to force a choice between paying again and collapsing; \S\ref{sec:insight} shows that it does not.

\section{Key Insight: Sharing Changes Only Correlations}
\label{sec:insight}

\subsection{Setting and the Observation}
\label{sec:setting}

A \emph{request} $r$ is a node (\S\ref{sec:model}) with the values of its declared inputs; for a model call, the node includes the model and its sampling parameters. Running $r$ draws an output from a distribution $O(\cdot\mid r)$. A \emph{run} $u$ has a persistent identity; it runs a program on \emph{cases}, the task inputs it serves, and runs that share samples form a \emph{group} $g(u)$. The $k$-th time $u$ issues $r$ is the $k$-th \emph{occurrence} of $r$ in $u$. The store holds one sample $\xi_a\sim O(\cdot\mid r)$ for each \emph{address} $a=(g,r,j)$, $j=1,2,\ldots$, generated when first read; samples at distinct addresses are independent. The numbering rule is
\begin{equation}
\text{the $k$-th occurrence of $r$ in $u$ reads } \xi_{(g(u),\,r,\,k)} .
\label{eq:rule}
\end{equation}
This is the rule of Cache Saver and Mnimi~\citep{potamitis2025cachesaver,dai2026mnimi}, whose namespaces roughly play the role of runs within one process. Groups are the layer we add: runs in one group read the same list of samples, and different groups' lists are independent.

Programs are adaptive: the requests a run issues depend on the outputs it has read, so the set $S_u$ of addresses that $u$ reads is random. We treat random cached nodes here; \S\ref{sec:model} adds the other kinds. In Figure~\ref{fig:three-behaviours}c, the test generator called twice reads $j=1,2$, an edit in the same group reads the same two batches, and a replicate draws its own.

Our design rests on one observation: \emph{sharing a sample never changes the distribution that any single run sees; it changes only the correlation between runs.} Soundness is therefore a property of each run, which \sysname{} can guarantee (\S\ref{sec:soundness}), and whether sharing helps is a property of several runs, which depends on how their outputs are used (\S\ref{sec:design-choice}). Numbering separates the two: each repeat within a run reads a sample that this run has not read, which for it is fresh, while another run may read it without paying.

\subsection{Consequence 1: Numbered Reuse Is Sound for Any Node}
\label{sec:soundness}

\begin{proposition}[Soundness]
\label{prop:soundness}
Let run $u$ have a program and cases that do not depend on the samples in the store. Suppose that (C1)~$u$ never reads the same address twice, and (C2)~which address $u$ reads next is determined by its program, its cases and the values it has already read, never by the value of a sample it has not read. Then, in any graph and for any adaptive program, the outputs that $u$ reads have the same joint distribution as when every call samples afresh.
\end{proposition}

The proof (Appendix~\ref{app:proofs}) is an induction over reads: by (C1) each read targets an address new to $u$, and by (C2) it was chosen without looking at its value, so given everything $u$ has read, the sample is distributed as $O(\cdot\mid r)$, whether or not other runs have read it. Rule \eqref{eq:rule} gives (C1); a run resumed after a crash continues one execution, so its re-reads are not second reads (\S\ref{sec:runs}).

\paragraph{Remarks.} Numbering in order of arrival satisfies (C2) when arrival order carries no information about unread samples, as when repeats follow data dependencies or are issued together (Appendix~\ref{app:c2}; \S\ref{sec:groups}). A program that branches on latency, such as a client that retries on a timeout, is outside the precondition, because a hit returns at once however long its sample took; \sysname{} therefore retries failed calls itself (\S\ref{sec:concurrency}; Appendix~\ref{app:remarks}).

\subsection{Consequence 2: Sharing Is an Experimental-Design Choice}
\label{sec:design-choice}

Sharing pays for each address once: the cost of a set of runs is the price of the union of their read sets $\bigcup_u S_u$ plus that of uncached calls, so sharing saves the price of the addresses read by more than one run. Let a \emph{use} of the outputs be a statistic $T=\sum_u w_u\,h(Y_u)$, where $Y_u$ is the output of run $u$ and $h$ is a score.

\begin{proposition}[Sharing changes only covariances]
\label{prop:identity}
Under the conditions of Proposition~\ref{prop:soundness},
\[
\begin{aligned}
\mathrm{Var}_{\mathrm{shared}}(T)&-\mathrm{Var}_{\mathrm{indep}}(T)\\
&=\textstyle\sum_{u\neq v}w_u w_v\,\mathrm{Cov}\bigl(h(Y_u),h(Y_v)\bigr),
\end{aligned}
\]
where the covariances arise only through addresses that $u$ and $v$ both read and vanish between groups.
\end{proposition}

Every variance term is unchanged by Proposition~\ref{prop:soundness}, so only covariances remain (Table~\ref{tab:uses}). Choosing common or independent random numbers by what is estimated is classical in simulation~\citep{schruben1978rna,chen2012crnkriging,pearce2022bocrn}; groups carry the choice to runs of agentic programs, with reused outputs in place of random-number streams.

\begin{table}[t]
\centering
\footnotesize
\caption{Uses of outputs, what sharing does to them (Proposition~\ref{prop:identity}), and the default grouping that follows.}
\label{tab:uses}
\vskip 0.1in
\setlength{\tabcolsep}{3pt}
\begin{tabular}{@{}>{\raggedright\arraybackslash}p{0.25\columnwidth}>{\raggedright\arraybackslash}p{0.38\columnwidth}>{\raggedright\arraybackslash}p{0.31\columnwidth}@{}}
\toprule
Use & Effect of sharing & Default \\
\midrule
Alone\newline one $w_u\neq 0$ & none; pure saving & either \\
\addlinespace[2pt]
Compared\newline $\sum_u w_u=0$ & a difference's variance falls if the covariance is positive & one group \\
\addlinespace[2pt]
Averaged\newline all $w_u\geq 0$ & variance rises by the covariance & separate groups \\
\addlinespace[2pt]
Nonlinear\newline max, threshold & means kept; win and tie rates change & score winners in a new group \\
\bottomrule
\end{tabular}
\end{table}

\paragraph{Compared outputs.} The variance of a difference falls when the two outputs are positively correlated, which holds if both are monotone in the same direction in the shared samples~\citep{fortuin1971fkg,glasserman1992crn}, and is not guaranteed otherwise (\S\ref{sec:q3}). Unlike common random numbers and their LLM version~\citep{benz2026coupled}, reusing whole outputs needs no control of the sampler and cuts cost while it cuts variance.

\paragraph{Averaged outputs.} The variance of an average rises by exactly the covariance that sharing creates, the trade-off Haas analysed for result caching within one simulation experiment~\citep{haas2014resultcaching}; its size depends on how much the shared samples determine the average (\S\ref{sec:q3}; Appendix~\ref{app:res-q3}). Runs whose outputs are averaged, or pooled into one dataset, go into separate groups.

\paragraph{Nonlinear uses and selection.} A maximum or a threshold keeps each candidate's mean but changes the probabilities of winning and of ties~\citep{kim2006selecting}: under sharing, exact ties rose from 0.14 to 0.18 in ProTeGi's selection rounds and from 0.42 to 0.48 in GEPA's minibatch decisions. Scoring a candidate on the shared samples that selected it reuses a test set, which the precondition of Proposition~\ref{prop:soundness} excludes; selected programs, and a developer's final version, are therefore scored on new cases in a new group. In group-normalized policy updates, a shared tool result can even reverse the expected update~\citep{gupta2026toolcache}.

\paragraph{Defaults.} Runs to be compared share a group; replicates and runs to be averaged get separate ones; a run that names no group gets a new one and shares nothing; deterministic nodes create no covariance and are shared by all groups. Since a request does not include the case that issues it (\S\ref{sec:model}), an average over the cases of one run never shares.

\section{Design}
\label{sec:design}

\subsection{Overview}
\label{sec:principles}

Section~\ref{sec:insight} reduces soundness to conditions on how each run reads and leaves one choice, whether runs share, to the user. \sysname{} makes the conditions hold for each declared node (\S\ref{sec:model}) in every deployment (\S\S\ref{sec:runs}--\ref{sec:concurrency}), carries the choice in groups (\S\ref{sec:groups}), and keeps agent code unchanged (\S\ref{sec:impl}).

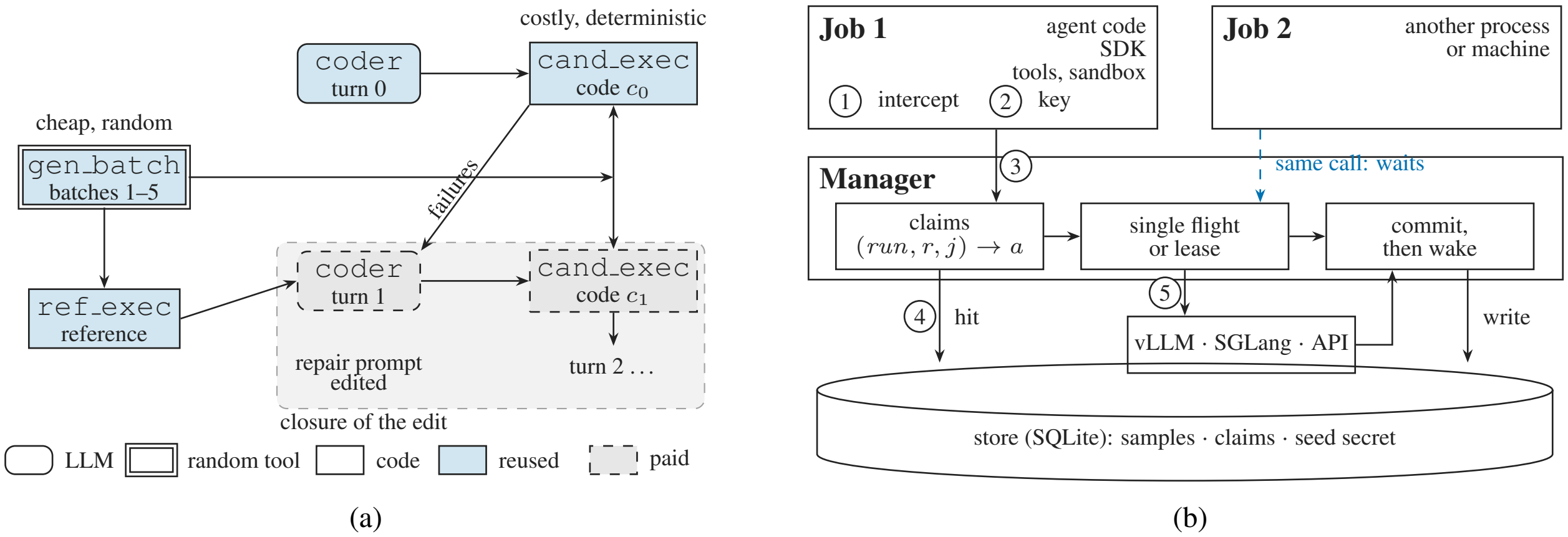
\begin{figure*}[t]
\centering
\begin{minipage}[b]{0.49\textwidth}
\centering
\begin{tikzpicture}[fig, x=1mm, y=1mm,
    nm/.style={font=\scriptsize\ttfamily},
    sub/.style={font=\scriptsize, align=center}]
  \node[rnd, hit, minimum width=16mm] (gen) at (10,-11) {\texttt{gen\_batch}\\[-2pt]\scriptsize batches 1--5};
  \node[code, hit, minimum width=16mm] (ref) at (10,-26) {\texttt{ref\_exec}\\[-2pt]\scriptsize reference};
  \node[llm, hit] (c0) at (37,0) {\texttt{coder}\\[-2pt]\scriptsize turn 0};
  \node[llm, miss] (c1) at (37,-22) {\texttt{coder}\\[-2pt]\scriptsize turn 1};
  \node[code, hit, minimum width=16mm] (x0) at (64,0) {\texttt{cand\_exec}\\[-2pt]\scriptsize code $c_0$};
  \node[code, miss, minimum width=16mm] (x1) at (64,-22) {\texttt{cand\_exec}\\[-2pt]\scriptsize code $c_1$};
  \node[sub] (more) at (64,-31) {turn 2 \dots};
  \draw[flow] (c0) -- (x0);
  \draw[flow] (c1) -- (x1);
  \draw[flow] (gen.east) -- (64,-11) coordinate (bus);
  \draw[flow] (bus) -- (x0.south);
  \draw[flow] (bus) -- (x1.north);
  \draw[flow] (gen) -- (ref);
  \draw[flow] (x0.south west) -- node[sub, pos=0.62, above, sloped, inner sep=1pt] {failures} (c1.north east);
  \draw[flow] (ref.east) -- (c1.west);
  \draw[flow] (x1) -- (more);
  \node[sub, anchor=north] (edit) at (37,-28.5) {repair prompt\\[-2pt]edited};
  \begin{scope}[on background layer]
    \node[closure, fit=(c1)(x1)(more)(edit)] (cl) {};
  \end{scope}
  \node[sub, anchor=north west, inner sep=1pt] at (cl.south west) {closure of the edit};
  \node[sub, anchor=south] at (gen.north) {cheap, random};
  \node[sub, anchor=south] at (x0.north) {costly, deterministic};
  \begin{scope}[shift={(2,-41)}, every node/.style={font=\scriptsize}]
    \node[llm, minimum width=5mm, minimum height=3mm, inner sep=0pt] (l1) at (0,0) {};
    \node[anchor=west] at (l1.east) {LLM};
    \node[rnd, minimum width=5mm, minimum height=3mm, inner sep=0pt] (l2) at (13,0) {};
    \node[anchor=west] at (l2.east) {random tool};
    \node[code, minimum width=5mm, minimum height=3mm, inner sep=0pt] (l3) at (33,0) {};
    \node[anchor=west] at (l3.east) {code};
    \node[code, hit, minimum width=5mm, minimum height=3mm, inner sep=0pt] (l4) at (46,0) {};
    \node[anchor=west] at (l4.east) {reused};
    \node[code, miss, minimum width=5mm, minimum height=3mm, inner sep=0pt] (l5) at (62,0) {};
    \node[anchor=west] at (l5.east) {paid};
  \end{scope}
\end{tikzpicture}
\end{minipage}\hfill
\begin{minipage}[b]{0.49\textwidth}
\centering
\begin{tikzpicture}[fig, x=1mm, y=1mm,
    lab/.style={font=\scriptsize},
    part/.style={box, minimum height=7mm, font=\scriptsize}]
  \node[box, minimum width=37mm, minimum height=13mm, anchor=north west] (j1) at (0,0) {};
  \node[font=\footnotesize\bfseries, anchor=north west] at (j1.north west) {Job 1};
  \node[lab, anchor=north east, align=right] at (j1.north east) {agent code\\[-1pt]SDK\\[-1pt]tools, sandbox};
  \node[box, minimum width=37mm, minimum height=13mm, anchor=north east] (j2) at (80,0) {};
  \node[font=\footnotesize\bfseries, anchor=north west] at (j2.north west) {Job 2};
  \node[lab, anchor=north east, align=right] at (j2.north east) {another process\\[-1pt]or machine};
  \node[stepno] at ($(j1.south west)+(4,3)$) {1};
  \node[lab, anchor=west] at ($(j1.south west)+(6.2,3)$) {intercept};
  \node[stepno] at ($(j1.south west)+(21,3)$) {2};
  \node[lab, anchor=west] at ($(j1.south west)+(23.2,3)$) {key};
  \node[box, minimum width=80mm, minimum height=13mm, anchor=north west] (m) at (0,-16) {};
  \node[font=\footnotesize\bfseries, anchor=north west] at (m.north west) {Manager};
  \node[part, minimum width=22mm] (claims) at (14,-24.5) {claims\\[-1pt]$(\mathit{run}, r, j)\to a$};
  \node[part, minimum width=22mm] (flight) at (40,-24.5) {single flight\\[-1pt]or lease};
  \node[part, minimum width=22mm] (commit) at (66,-24.5) {commit,\\[-1pt]then wake};
  \node[box, minimum width=22mm, minimum height=6mm, font=\scriptsize, align=center] (be) at (46,-36)
    {vLLM $\cdot$ SGLang $\cdot$ API};
  \node[store, minimum width=78mm, minimum height=9mm, aspect=0.12] (store) at (40,-46)
    {\scriptsize store (SQLite): samples $\cdot$ claims $\cdot$ seed secret};
  \draw[flow] (j1.south -| 20,0) -- node[stepno, pos=0.5, right=1pt] {3} (claims.north -| 20,0);
  \draw[flow] (claims) -- (flight);
  \draw[flow] (flight) -- (commit);
  \draw[flow] (claims.south) -- node[stepno, pos=0.5, left=1pt] {4} node[lab, pos=0.5, right=1pt] {hit}
    (claims.south |- store.north);
  \draw[flow] (flight.south) -- node[stepno, pos=0.5, left=1pt] {5} (flight.south |- be.north);
  \coordinate (cin) at ($(commit.south)+(-4,0)$);
  \coordinate (cout) at ($(commit.south)+(4,0)$);
  \draw[flow] (be.east) -| (cin);
  \draw[flow] (cout) -- node[lab, pos=0.5, right=1pt] {write} (cout |- store.north);
  \draw[reuse] (j2.south -| 48,0) -- node[lab, pos=0.45, right=1pt, text=cours] {same call: waits} (flight.north -| 48,0);
\end{tikzpicture}
\end{minipage}\\[2pt]
\begin{minipage}{0.49\textwidth}\centering\small (a)\end{minipage}\hfill
\begin{minipage}{0.49\textwidth}\centering\small (b)\end{minipage}
\caption{(a)~One of the four attempts of the code-repair agent as a growing DAG, rerun after an edit to the repair prompt in the same group: only the edit's closure, the edited node and its descendants (shaded), is generated again; the final check on MBPP's assertions is omitted. (b)~The life of one call: interception and key (1--2), claim (3), and a stored value (4) or one execution, committed before any waiter wakes (5); another job that makes the same call waits for the same result. Uncached nodes execute directly.}
\label{fig:example}
\end{figure*}

In Figure~\ref{fig:example}b, the SDK in a job, a process that runs agent code, intercepts a registered call and computes its key (\S\ref{sec:model}); the manager records a claim, the occurrence number this run reads, and resolves the address (\S\ref{sec:runs}). A hit returns the stored value; on a miss, the manager generates a model sample itself or lends a tool call to the requester, and commits the result before waking waiters, including other jobs making the same call (\S\ref{sec:concurrency}). One manager and one SQLite store serve all jobs; tools and sandboxes run in the jobs.

\subsection{A Unified Node Model}
\label{sec:model}

A run is an append-only DAG of node instances that grows as the program executes. A \emph{node} is registered in advance with attributes (for a model node, the prompt template, model and sampling policy; for a tool, its source revision) and declared input ports, and each call creates an instance of it whose inputs bind to outputs of existing instances, so a loop creates new instances in each round. Resumption and exact replay further require that what a run creates is a deterministic function of its cases and the outputs it read, and that every external interaction goes through a node; randomness drawn outside any node only lowers reuse.

\begin{proposition}[Representation]
\label{prop:representation}
Every terminating agent workflow can be written as a growing DAG of registered nodes without changing any run's output distribution.
\end{proposition}

Interception performs this construction at run time (Appendix~\ref{app:proofs}).

Each node declares two independent properties, whether its output is random and whether it is cached. A random cached node reads one \emph{numbered stream} per group: the list of its request's samples in that group, of which a run's $k$-th occurrence of the request reads the $k$-th (rule~\eqref{eq:rule}). A deterministic cached node reads one global value. An uncached node runs on every call, drawing anew if it is random; its descendants still hit when their inputs are unchanged, because matching is by value. The registrant of a cached node vouches that its output distribution is stationary and depends only on the node and its inputs (\S\ref{sec:limits}). Proposition~\ref{prop:soundness} then covers all four cases, since a deterministic cached node returns a point mass and an uncached node runs afresh. Registration rejects a deterministic cached model node that does not pin greedy decoding, a distinction a request-level cache cannot make.

The \emph{key} of a request is the node's definition and the values of its declared inputs, not its position in the code or the case it serves, so identical requests from different cases of one run are repeats within the run. Upstream outputs enter by value, so when a deterministic node maps different inputs to the same output, its descendants hit. A tool's revision covers its source and version, and a self-hosted model's revision hashes the files that define it, so new weights change every key and the store needs no invalidation; behind an API, the revision is only the model's name (\S\ref{sec:limits}). A random cached tool receives an \texttt{rng} seeded with the HMAC of its sample's address under a secret kept in the store. Every process that computes the same address therefore gets the same result, which makes concurrent execution safe (\S\ref{sec:concurrency}), and an expensive random node can be split into a cheap random source and an expensive deterministic part, which hits whenever the source repeats a sample. Model calls cannot be split, which is why whole outputs are reused.

In the running example (Figure~\ref{fig:example}a), the model node \texttt{coder} and the test generator \texttt{gen\_batch} are random and cached, and the sandbox tools are deterministic and cached, so after an edit to the repair prompt the first turns, the test batches and the executions they feed hit.

\subsection{Sharing Semantics: Numbered Streams and Groups}
\label{sec:groups}

Each group owns one numbered stream per random cached request. In dynamic execution, the occurrence number is assigned when a request reaches the manager, not when its sample completes: short outputs finish first, so numbering at completion would violate (C2): the first of four samples of a prompt then averaged 24.9 tokens against 28.9 for native sampling ($p=0.0001$), whereas under arrival-order numbering every rank matched native sampling (\S\ref{sec:q1}). \texttt{s.group(name)} names a group, and the same name is the same group; without a name it creates a new group, so a run that names none shares nothing.

\subsection{Persistent Runs and Claims}
\label{sec:runs}

Which sample a run reads next is stored, not held in memory. For every read, the manager records a claim, (run, request, number) mapped to an address, in the atomic section that resolves the address and in the same SQLite store as the samples, so claims and samples commit together. A run never claims a number twice, which gives (C1); a new run, in any process and whatever client object it uses, claims from 1 upwards and so reads what its group already holds; and resuming a run re-reads its claimed samples in claim order and generates only what is missing. Several processes can share one run through an HTTP endpoint, with numbers assigned centrally, which preserves (C2), and a run can be marked ambient to receive calls from thread pools that do not inherit its context.

\subsection{Concurrency and Failures}
\label{sec:concurrency}

Identical work in flight executes once, and a committed sample is never paid for twice. For model calls, the store lookup, the lookup of flights in progress and the creation of a flight happen without an intervening wait, so an address has at most one flight, on which all other requests for it wait. The manager owns generation: a flight completes even if its requester disconnects, and the manager, not the client, retries failed generations, since a client's retry could choose a sample by its outcome. Cached tools run in the jobs, so the manager hands out leases instead: the first requester of an address executes the tool, the others wait, and a waiter takes over within 30\,s if the holder dies or freezes. If two executions finish, the first write wins and the later writer receives the stored value, which is correct because a result is a function of its address.

A sample is committed before any waiter is woken, and with group commit no reply leaves before the commit that covers it. Hence an address holds at most one sample over all history, no reader sees a partially written sample, and a manager crash loses only the generations in flight, which are paid for again; since a crash interrupts long generations more often, the samples kept for those flights can lean short, by at most the share of retried calls (Appendix~\ref{app:res-q1}). Single flight with take-over has precedents in Prefect and Flyte~\citep{prefect_caching,flyte_caching}, and commit before visibility in durable execution~\citep{temporal_durable_execution}.

\subsection{Static Graphs: Exact Replay and Forecasts}
\label{sec:static}

When a graph is declared in advance, \sysname{} executes it itself and numbers each random read by its position in a canonical order of instances, whatever order its request arrives in, so running a program again replays its samples from the store byte for byte, whether or not the inference engine is deterministic. When every node outside an edit's closure (the changed nodes and their descendants) is cached, only requests in the closure can be new (Appendix~\ref{app:closure}), so \sysname{} predicts the calls of an edit by looking up every address without claiming or generating. For agent code, a forecast run executes the agent and returns a stand-in for each model call that misses, so the result is an estimate (\S\ref{sec:q4}).

\section{Implementation}
\label{sec:impl}

\sysname{} consists of a Python SDK, a manager process and a SQLite store. An existing agent registers its nodes (Figure~\ref{fig:code} in Appendix~\ref{app:setup}), wraps its client with \texttt{s.wrap(OpenAI())}, which routes chat completions, streamed and tool-calling ones included, through \sysname{}, and runs inside \texttt{s.run(group)}; \texttt{intercept} does the same for every client a framework creates inside a block, and frameworks that bypass the OpenAI client use a compatible HTTP endpoint. Six libraries ran unmodified in seven client configurations (the OpenAI client, synchronous and asynchronous, LiteLLM, DSPy, LangGraph, LlamaIndex and the OpenAI Agents SDK), with task success 1.00 with and without \sysname{}. The manager dispatches flights awaited by more jobs first, then round-robin across jobs, to vLLM, SGLang or an API, and keeps a ledger with one row per attempt of every generation. The store is one append-only SQLite database in WAL mode with full synchronization and group commit; a model change makes old entries unreachable rather than wrong. The SDK, manager, store and key code amount to about 5,200 lines of Python, tested by 342 tests. This code is released unchanged at \url{https://github.com/Bowen-Sun-0728/Copula}; the static-graph executor (\S\ref{sec:static}) and the experiment scripts are not part of the release.

\section{Evaluation}
\label{sec:eval}

\subsection{Setup}
\label{sec:eval-setup}

We evaluate four workloads: the synthetic-data pipeline (\S\ref{sec:bg-random}), with 22 single-step edits, edits chosen by a coding agent, and a base run with 8 edits over 480 seed problems; GEPA on MuSiQue with Qwen3.5-9B and on HoVer with Qwen3-8B, and ProTeGi on MATH with Qwen2.5-1.5B, over 24--32 seeds per arm, with held-out cases outside the optimizers' data; and the code-repair agent with Qwen3.5-9B on 322 MBPP problems. An \emph{arm} is one configuration, run with \sysname{} (ON) or without reuse (OFF, every sample drawn afresh). ON runs put a base run and its edits in one group and each A/B pair in its own group. Each optimizer run reads through \emph{slot groups} of its own, and an evaluation that reads several slot groups runs as one run in each: the programs compared in one decision read common samples, a program that evaluates a case again draws new ones, and no group spans two optimizer runs, so the seeds of an arm are independent replicates. Appendix~\ref{app:setup} gives models, engines, hardware and the slot rule.

Cost is the ratio between ON and OFF, with 95\% confidence intervals, of generated completion tokens, of the task model's GPU time priced per call in A100 GPU-seconds by a model fitted on calibration runs, or of executor CPU seconds in the sandbox. Wall-time ratios are geometric means over interleaved blocks. Quality is measured on outputs: held-out scores of the starting and final programs, read on held-out cases in new groups (\S\ref{sec:design-choice}); pass rates on MBPP's three assertions; and yield, judge pass and agreement with greedy reference answers.

\subsection{Correctness}
\label{sec:q1}

Differential testing checked every read of 5,000 random programs on \sysname{} itself, with random and uncached nodes, nested runs, group switches and 5,055 crash-and-resume cycles, against an independent reference model of the semantics: no program violated it, and no address was generated twice. Mutation testing caught all 11 seeded faults, including deterministic values copied per group and random tools seeded without the occurrence number. On a real model (64,032 samples), no occurrence number's samples differed significantly from native sampling (smallest Holm-adjusted $p=0.61$), and reused samples were byte-identical. Fault injection killed agents, the manager and inference replicas: resumed agents wasted no generation, a killed manager lost at most 14 in-flight generations per trial and never a delivered sample, and replica deaths cost only retries.

\subsection{End-to-End Savings and Quality}
\label{sec:q2}

\begin{table*}[t]
\centering
\footnotesize
\caption{End-to-end cost and quality, ON relative to OFF. Quality differences are ON $-$ OFF; $^\dagger$90\% interval, equivalence margin $\pm0.02$; $^\ddagger$95\% interval. Ratios without an interval are totals over the row's edits; the base run is not counted.}
\label{tab:e2e}
\vskip 0.05in
\setlength{\tabcolsep}{4pt}
\begin{tabular}{@{}>{\raggedright\arraybackslash}p{0.13\textwidth}>{\raggedright\arraybackslash}p{0.21\textwidth}>{\raggedright\arraybackslash}p{0.12\textwidth}>{\raggedright\arraybackslash}p{0.17\textwidth}>{\raggedright\arraybackslash}p{0.30\textwidth}@{}}
\toprule
Workload & Runs & Measure & Cost ratio [95\% CI] & Quality \\
\midrule
Pipeline & 22 single-step edits & tokens & 0.394 & not measured \\
 & edits chosen by an agent & tokens & 0.49 [0.38, 0.61] & not measured \\
 & 8 edits of a base run & tokens & 0.411 & agreement $+0.008$ [$-0.009$, $+0.025$]; yield $-0.010$ [$-0.022$, $+0.003$] \\
 & latency of 48 edits & wall time & 0.362 [0.345, 0.381] & --- \\
\addlinespace[2pt]
ProTeGi, MATH & 32 seeds per arm & priced & 0.416 [0.388, 0.447] & $-0.003$ [$-0.012$, $+0.005$]$^\dagger$ \\
GEPA, MuSiQue & 32 seeds per arm & priced & 0.686 [0.641, 0.734] & F1 $-0.001$ [$-0.009$, $+0.007$]$^\dagger$ \\
GEPA, HoVer & 24 seeds per arm & priced & 0.632 [0.591, 0.676] & lift ratio $\rho=1.23$ [1.01, 1.55] \\
\addlinespace[2pt]
Code repair & 3 edits of a base run & tokens; CPU & 0.34; 0.39 & pass rate $-0.016$ [$-0.034$, $+0.002$]$^\ddagger$ \\
\bottomrule
\end{tabular}
\end{table*}

\paragraph{Pipeline development.} Edits to the pipeline cost 0.39--0.49 of the tokens of rerunning without reuse, with no significant difference in reference agreement or yield (Table~\ref{tab:e2e}; the 8 edits ran on a standalone driver with the same rule, Appendix~\ref{app:setup}). With every step on a 32B model, \sysname{} paid 0.391 of no reuse (Appendix~\ref{app:res-q2}). For successive edits, the time from edit to result was 0.362 of rerunning without reuse (geometric mean of 48 paired ratios), 2.8$\times$ sooner.

\paragraph{Optimizers.} GEPA and ProTeGi kept held-out quality equivalent at 0.42--0.69 of the task model's GPU cost. The proposer, the model that writes new candidates, is not counted; reuse does not reduce its calls, and with them GEPA on MuSiQue costs 0.71 instead of 0.69. The held-out lifts of ProTeGi and of GEPA on MuSiQue over the starting program were small (0.012--0.015), so these tests show only that quality stayed near the starting program's. On HoVer, where GEPA's lift is large, the ratio $\rho$ of ON's lift to OFF's was 1.23 [1.01, 1.55], and 1.10 [0.84, 1.54] in a re-run with the same seeds (cost 0.645; Appendix~\ref{app:res-q2}).

\paragraph{Code repair.} Over three edits of a base run, which raise the turn limit, the attempts and the tests, the agent used 0.34 of the tokens and 0.39 of the sandbox CPU of running without reuse, and an unchanged rerun generated and executed nothing. Pass rates differed by $-0.016$ [$-0.034$, $+0.002$]. The four ON runs share one group and so reflect one draw of the shared samples; the same configuration, prompt A of the A/B test in \S\ref{sec:q3}, passed 0.880 over its 20 independent groups, against 0.870 for the base run without reuse.

\paragraph{Sources of savings and forecasts.}
\label{sec:q4}
Savings follow $q$, the share of a full run's cost in the edited node and its descendants: over 22 single-step pipeline edits, the rank correlation of cost with $q$ was 0.78 among the 14 edits that change a node's content, and 21 of 22 cost at most $q+0.02$ (Figure~\ref{fig:q} in Appendix~\ref{app:res-q4}). Edits to deterministic code nodes, such as parsing, voting and filtering, cost 0.000--0.035 of a rerun. For static graphs, the forecast of an edit's calls was an upper bound for all 7,170 executions from two optimizers, exact for 91.5\% of them, with a total overestimate of 1.2\%. For agent code, forecasts of 62 runs had rank correlation 0.994 with the calls paid and a median error of 1.0\%, and took 1.7\,s without any model call.

\subsection{Sharing and Statistics}
\label{sec:q3}

\begin{figure}[t]
\centering
\includegraphics{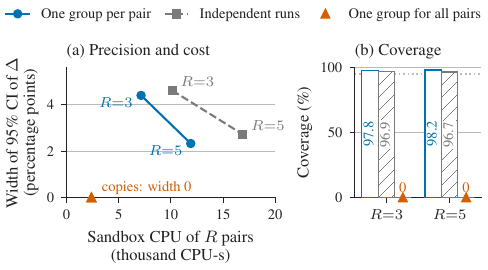}
\caption{Replicated A/B test of two repair prompts, A and B, on 322 problems. A \emph{pair} is one run with each prompt, and $\Delta$ is B's pass rate minus A's; each experiment estimates the mean $\Delta$ from $R$ of 20 pairs. Designs: one group per pair (the two runs of a pair read the same samples), independent runs (each run reads its own), and one group for all pairs. (a)~Width of the 95\% CI of the mean $\Delta$ against the sandbox CPU that the $R$ pairs cost. (b)~Share of experiments whose CI contains the mean $\Delta$ over all 20 pairs (the pool mean); the dotted line is the nominal 95\%. With one group for all pairs, every pair copies the first, so the CI has zero width and never contains the pool mean.}
\label{fig:n2}
\end{figure}

\paragraph{Replicated A/B tests.} We compared two repair prompts over 20 replicated pairs (Figure~\ref{fig:n2}). With one group per pair, paired confidence intervals over subsets of $R$ pairs covered the \emph{pool mean}, the mean difference over all 20 pairs, in 97.8\% ($R=3$) and 98.2\% ($R=5$) of subsets, as often as independent runs (96.9\%, 96.7\%), and at $R=5$ they were 15\% narrower. Overlapping subsets of the pool's own pairs over-cover even under a valid design (about 95.5\% and 96.5\%), so this shows that sharing within pairs does not weaken the intervals, not their exact level. Equal precision cost 0.51 [0.47, 0.55] of independent runs in sandbox CPU and 0.59 [0.54, 0.64] in tokens.

\paragraph{Comparisons inside optimizers, and averages.} In replays of the logged comparisons of three runs per optimizer, sharing made a candidate's score and that of the program it competes against positively correlated (median $r$ 0.31 and 0.30), and the variance of their difference times its cost was 0.45 (GEPA) and 0.32 (ProTeGi) of that without sharing. The sign is not guaranteed: variance rose under sharing in 34\% and 39\% of decisions, against 49\% under permuted labels, the share expected by chance with 4--6 replays. Averaging shared runs loses information: code-repair pairs in one Cache Saver directory, sharing first turns, correlated at 0.16 [0.02, 0.29], so nominal 95\% intervals from 5 or 10 pairs covered 91\% or 85\% (Appendix~\ref{app:res-q3}).

\subsection{Existing Systems and Concurrency}
\label{sec:q5}

\begin{table}[t]
\centering
\footnotesize
\caption{Existing systems and reuse rules. W, workload and unit: P, pipeline (a base run and 8 edits unless labelled), tokens; G, GEPA on HoVer, priced GPU time; A, code-repair agent, sandbox CPU. Cost: the system's $\div$ \sysname{}'s on the same runs; no reuse costs 1.6--3.6 on these edits. Results: what outputs lose; ---, none (quality, where measured, as \sysname{}'s). sim.: replayed logs. $^a$Tokens, against a cache per pair. $^b$Mock backend.}
\label{tab:systems}
\vskip 0.05in
\setlength{\tabcolsep}{1.6pt}
\begin{tabular}{@{}>{\raggedright\arraybackslash}p{0.39\columnwidth}cr@{\hspace{5pt}}>{\raggedright\arraybackslash}p{0.385\columnwidth}@{}}
\toprule
System, configuration & W & Cost & Results \\
\midrule
\multicolumn{4}{@{}l}{\emph{Keyed by request}} \\
DSPy cache, per run & G & 1.06 & 0.01\% of calls collapsed \\
Exact match, base run & P & 0.09 & 25\% distinct problems \\
DataDreamer & P & 1.43 & --- \\
\multicolumn{4}{@{}l}{\emph{Whole steps or deterministic nodes}} \\
Curator & P & 1.76 & --- \\
Deterministic only (sim.) & P & 2.42 & --- \\
\multicolumn{4}{@{}l}{\emph{Cache Saver}} \\
Edits with equal samples & P & 0.99 & --- \\
Edits with more samples & P & 1.47 & --- \\
A cache per A/B pair & A & 1.08 & --- \\
Replicates in one cache & A & 0.65$^a$ & 95\% CIs cover 91\% \\
Random few-shot step & P & 2.31 & --- \\
Memoized sandbox & A & 2.38 & --- \\
\quad + fixed test seed & A & 1.07 & one test set for all runs \\
4 jobs, one directory & P, A & n/a & 3 of 4 jobs crashed \\
4 jobs, a directory each & P & 3.55 & --- \\
 & A & 1.87 & --- \\
2 machines, our locks & P & 1.03 & workers got one sample$^b$ \\
\bottomrule
\end{tabular}
\end{table}

Table~\ref{tab:systems} prices existing systems and reuse rules against \sysname{}. Caches keyed by request cost as little as \sysname{} or less by collapsing repeats such as votes (\S\ref{sec:bg-random}); DSPy's hits in GEPA are nearly all comparisons, which \sysname{} shares too. DataDreamer~\citep{patel2024datadreamer} repays whole requests that ask for more samples; reusing whole steps (Curator,~\citealp{curator2026}) or only deterministic nodes (workflow systems, Table~\ref{tab:prior}) costs 1.8--2.4 times as much. Under the usage rule (\S\ref{sec:design-choice}), Cache Saver matches \sysname{} on model calls in one process, but its package redraws every sample of a request when an edit asks for more (Appendix~\ref{app:cachesaver}).

We also ran a base run and three edits of the pipeline and of the agent as four concurrent processes. On one machine the pipeline's four cost 1.13 base runs, as much as in sequence (1.15), against 4.02 without reuse, and finished in 76.5\,s against 91.0\,s and 243\,s; split over two machines, with the manager on a third behind a byte relay (0.07--0.09\,ms per call), they cost 0.276 of no reuse in 79\,s. The agent's four used 0.524 of the sandbox CPU and 0.476 of the tokens of no reuse, passing 0.850 of problems against 0.860, and none of 14,671 executions ran twice (Appendix~\ref{app:res-q5}). Cache Saver presents a single-process library, so its rows with several jobs test a use it does not claim.

\subsection{Overhead}
\label{sec:q6}

In interleaved blocks of a four-step agent on a dedicated inference server, wall time with \sysname{} was 0.992 [0.988, 0.997] of direct calls without caching and 1.005 [0.974, 1.038] with caching in a fresh group; \sysname{} added a median 11.4\,ms per call, 0.09\% of a model call's time, and one manager serves 1,000--2,100 calls per second against a peak demand of 60 (Appendix~\ref{app:res-q6}). The pipeline's cost ratio did not depend on the inference engine (0.417 on SGLang, 0.411 on vLLM) or the dataset (0.418 on GSM8K problems).

\section{Discussion and Limitations}
\label{sec:limits}

\paragraph{Where reuse does not help.} Reuse saves only repeated work. An edit to the first step of a pipeline changes every downstream request and cost 1.011 of the tokens of a rerun; a program that makes one call has nothing to reuse after an edit; and requests for different inputs almost never coincide (Appendix~\ref{app:res-bg}), as in serving. For agents that accumulate a history, edits late in the history cost little (0.48 of the tokens and 0.30 of the sandbox CPU of a rerun for more repair turns), whereas an edit at its start, such as the system prompt, changes every later request, a case we did not measure. Replicates and runs to be averaged share nothing by design. On MuSiQue's long prompts, adding prefix caching to \sysname{} cost 12\% more GPU time (Appendix~\ref{app:res-q6}), so the combination should be priced rather than assumed.

\paragraph{Semantic boundaries.} The guarantees rest on declarations that \sysname{} cannot check. A cached node must declare every input: an undeclared dependency on files, global state or an external service produces wrong hits, as an audit that found 930 unsafe aliases in a cache keyed by arguments alone shows~\citep{syed2026pollard}; tools that depend on external state belong in uncached nodes. Declaring a node deterministic is a contract too: greedy decoding varies between runs~\citep{atil2025nondeterminism}, so such a node removes that variation from replicates. Behind an API the key holds only the model's name, so a provider that updates a model under a fixed name mixes two distributions in one list. Partial sharing~\citep{haas2014resultcaching} and Mnimi's composed cache scopes~\citep{dai2026mnimi} are future work.

\paragraph{Limits of the evidence.} We built every workload ourselves. Workload models range from 1.5B to 32B, but the 32B check covers one workload on one GPU. The comparison with Cache Saver across machines used two machines, partly a mock backend, and a byte relay; the other experiments ran on one machine with one GPU model. Closed API models were priced from our token counts, not called (Appendix~\ref{app:res-q6}). Only one optimizer setting had a large lift, and its re-run used the same seeds. Lease expiry and take-over are covered only by tests. \sysname{} has a single manager and an append-only store.

\section{Related Work}
\label{sec:related}

\paragraph{Caching LLM calls.} Exact-match caches in LangChain, LiteLLM, DSPy, AG2 and GPTCache~\citep{langchain2026cache,litellm2026,khattab2024dspy,wu2023autogen,bang2023gptcache} return one stored answer per request, semantic caches answer similar requests~\citep{gill2025meancache,li2024scalm,schroeder2026vcache}, and evaluation and data tools add a repeat index to the key by hand~\citep{inspectai2026,liang2023helm,promptfoo2026,patel2024datadreamer}; in a search over agent configurations, a cache keyed by prompt and model collapsed repeats~\citep{kumar2026practical}. We adopt the numbering of Cache Saver and Mnimi~\citep{potamitis2025cachesaver,dai2026mnimi} (Table~\ref{tab:prior}) and add declared nodes, persistent runs and an account of when to share.

\paragraph{Reuse in serving and workflows.} Inference engines reuse the KV state of shared prefixes~\citep{kwon2023vllm,zheng2024sglang,gim2024promptcache,yao2025cacheblend}, billed at a discount~\citep{openai2026promptcaching,anthropic2026promptcaching}; serving systems for LLM programs schedule requests and retain KV state by program structure~\citep{lin2024parrot,luo2025autellix,pan2025kvflow}, and Helium, FlowMesh and others reuse deterministic operator outputs across queries~\citep{wadlom2026helium,shen2025flowmesh,shen2026dynbranch}. They save the prefill of calls that still execute, or deterministic work; reuse removes whole sampled calls.

\paragraph{Incremental computation and durable execution.} Build systems and incremental computation skip steps whose inputs did not change~\citep{hammer2014adapton,mokhov2018build,salsa_docs,bazel_remote_cache,gunda2010nectar,xin2018helix}. Durable-execution engines such as Temporal and DBOS, and their agent integrations, replay journaled steps after a crash~\citep{temporal_durable_execution,dbos_transact,restate_docs,pydanticai_durable,syed2026pollard}, while several agent frameworks re-run completed work on resume~\citep{khan2026resume}. Shepherd, Inherit-MAS, Incr and Li et al.\ re-execute only what an edit or an external change affects~\citep{yu2026shepherd,wei2026inheritmas,xie2026incr,li2026ice} or reuse deterministic tool results across rollouts~\citep{vijayakumar2026tvcache}. They assume that recomputing a node reproduces its stored value, or replay within one execution.

\paragraph{Naming randomness.} Probabilistic programs name random choices by their place in execution~\citep{wingate2011lightweight,goodman2008church}, and parallel generators give each stream a sequence~\citep{lecuyer2002rngstreams,salmon2011random123,jax_prng_design}; both control the random source, which model APIs keep from callers~\citep{openai2026seed,atil2025nondeterminism,he2025nondeterminism}.

\paragraph{Variance reduction and evaluation.} Common random numbers reduce the variance of comparisons in simulation and in ranking and selection~\citep{glasserman1992crn,nelson1995crn,kim2006selecting}, and PEGASUS reuses scenarios to compare policies~\citep{ng2000pegasus}. Guidance for benchmarks and LLM evaluations recommends randomizing every source of variance and pairing differences~\citep{bouthillier2021variance,miller2024errorbars}, and ReasonBENCH measures run-to-run instability~\citep{potamitis2025reasonbench}. Prompt and program optimizers~\citep{khattab2024dspy,opsahlong2024mipro,agrawal2026gepa,pryzant2023protegi,yuksekgonul2025textgrad,yang2024opro,cheng2024trace} are our workloads; methods that allocate their evaluation budget~\citep{shi2024triple,schneider2025hbbops} are orthogonal.

\section{Conclusion}
\label{sec:conclusion}

A developer who reruns an agent after an edit need not choose between paying again and collapsing repeats that must be independent. Sharing a sample changes only the correlation between runs, so numbered reuse is sound for any declared random node, and whether runs share becomes a choice of experimental design, which \sysname{} carries to model and non-model nodes across processes, crashes and concurrent jobs. Reusing a random node is not a property of the node; it is a declaration of how its samples will be used.

\bibliography{refs}
\bibliographystyle{preprint}

\clearpage
\appendix
\section{Definitions and Proofs}
\label{app:proofs}

This appendix states the model of \S\ref{sec:insight} formally, proves Propositions~\ref{prop:soundness}--\ref{prop:representation}, and states and tests a fourth proposition, on edits, behind the closure condition of \S\ref{sec:static} and the bound $q$ of \S\ref{sec:q4}.

\subsection{Model}
\label{app:model}

\paragraph{Requests and the store.} A request $r=(n,x)$ is a registered node $n$ with the values $x$ of its declared inputs, and $O(\cdot\mid r)$ is its output distribution, a point mass if $n$ is deterministic. A cached node meets the node contract of \S\ref{sec:model}: $O(\cdot\mid r)$ does not change over time or across processes and depends only on $r$. For a random cached request $r$ and a group $g$, the store holds samples $\xi_{(g,r,j)}\sim O(\cdot\mid r)$, $j=1,2,\ldots$, independent across addresses; a sample is generated when its address is first read, which does not change its law. A deterministic cached request has one entry, shared by all groups, and an uncached call draws afresh each time.

\paragraph{Runs and reads.} A run $u$ has a program, cases and a group $g(u)$. Its calls create node instances, named by parent and creation index (\S\ref{sec:static}); which instances are created, and with which requests, depends on the cases, on the outputs of earlier instances and on the randomness $Z$ of condition (C2) below. A random cached instance $c$ with request $r_c$ is assigned an occurrence number $k_c$ and reads the address $a_c=(g(u),r_c,k_c)$. Let $c_1,c_2,\ldots$ be these instances in the order in which their numbers are assigned, $a_i$ their addresses and $y_i$ the values read, and let the history be $H_i=(\text{program},\text{cases},(c_1,a_1,y_1),\ldots,(c_i,a_i,y_i))$. The set $S_u$ of addresses that $u$ reads is random.

\paragraph{Conditions.} The precondition is that the programs and cases are independent of the samples in the store.
\begin{itemize}\setlength{\itemsep}{1pt}
\item[(C1)] $a_i\neq a_{i'}$ for $i\neq i'$.
\item[(C2)] There is randomness $Z$, independent of the samples, comprising scheduling, the program's uncached draws and any randomness it draws outside nodes, such that each pair $(c_i,a_i)$ is a function of $H_{i-1}$ and $Z$.
\end{itemize}
Condition (C2) is the formal form of the statement in \S\ref{sec:soundness}: which call is numbered next, and with which number, may depend on what the run has read and on timing, but the timing must not reveal samples. Rule~\eqref{eq:rule} gives (C1), because $k_c$ counts $u$'s earlier occurrences of $r_c$. The proof of Proposition~\ref{prop:soundness} uses only a weaker consequence of (C2):
\begin{itemize}\setlength{\itemsep}{1pt}
\item[(C2$'$)] given $H_{i-1}$, the pair $(c_i,a_i)$ is independent of the samples at the addresses of $g(u)$ other than $a_1,\ldots,a_{i-1}$.
\end{itemize}
(C2) implies (C2$'$): the event that $H_{i-1}$ takes a given value is an event on $Z$ together with conditions on the samples at $a_1,\ldots,a_{i-1}$, so given $H_{i-1}$, the variable $Z$, and with it $(c_i,a_i)$, stays independent of the unread samples. \emph{Fresh sampling} runs the same program on the same cases with every call drawing afresh, so that each instance, once created, draws its value from $O(\cdot\mid r_c)$ independently of everything before.

\subsection{\texorpdfstring{Proof of Proposition~\ref{prop:soundness}}{Proof of Proposition \getrefnumber{prop:soundness}}}
\label{app:proof-soundness}

\begin{lemma}
\label{lem:invariant}
Under the precondition, (C1) and (C2$'$), for every $i\geq 1$: given $(H_{i-1},c_i,a_i)$, the value $y_i$ has law $O(\cdot\mid r_{c_i})$; and given $H_i$, the samples at the addresses of $g(u)$ that $u$ has not read are independent, each with law $O(\cdot\mid r)$ for its request $r$.
\end{lemma}

\begin{proof}
By induction on $i$. Before the first read, the second statement is the precondition. Assume it holds for $H_{i-1}$, and let $U$ be the set of addresses of $g(u)$ outside $\{a_1,\ldots,a_{i-1}\}$; by (C1), $a_i\in U$. For $a\in U$ with request $r$, write $\xi_{U'}=(\xi_b)_{b\in U'}$ for $U'=U\setminus\{a\}$; for measurable sets $B$ and $D$,
\[
\begin{aligned}
&P\bigl(c_i=c,\,a_i=a,\,\xi_a\in B,\,\xi_{U'}\in D\mid H_{i-1}\bigr)\\
&\;=P(c_i=c,\,a_i=a\mid H_{i-1})\\
&\;\quad\times O(B\mid r)\,P(\xi_{U'}\in D\mid H_{i-1}),
\end{aligned}
\]
by (C2$'$) for the first factor and the induction hypothesis for the rest. Hence, given $(H_{i-1},c_i,a_i)$, the value $y_i=\xi_{a_i}$ has law $O(\cdot\mid r_{c_i})$ and is independent of the remaining unread samples, which keep their laws. Adding $(c_i,a_i,y_i)$ to the history gives the second statement for $H_i$.
\end{proof}

\begin{proof}[Proof of Proposition~\ref{prop:soundness}]
Deterministic cached instances return a point mass, whose stored value equals a recomputation by the node contract, and uncached instances draw afresh, as part of $Z$, whose law is the same under fresh sampling; so consider the random cached reads. By Lemma~\ref{lem:invariant}, the joint law of the schedule and the values factors as
\[
\textstyle\prod_i P(c_i,a_i\mid H_{i-1})\;\prod_i O(dy_i\mid r_{c_i}).
\]
Fix the values of all instances. The first product is then the probability of one complete schedule under a sequential choice whose probabilities, at each step, sum to one given the past; summed over all schedules it equals one. What remains is the law of fresh sampling, in which each instance draws from $O(\cdot\mid r_c)$ given the values of its ancestors. This is the statement of Proposition~\ref{prop:soundness}, and it needs only (C2$'$). The output of $u$ is a function of its cases, its instance values and $Z$; under (C2), the argument holds conditionally on $Z$, so the output, too, has the same law as under fresh sampling.
\end{proof}

Three remarks complete the proof's scope. First, a run that resumes after a crash re-reads its claimed addresses in claim order (\S\ref{sec:runs}); its history is unchanged and no number is claimed twice, so resumption is covered. Second, the store must hold draws from $O(\cdot\mid r)$. A flight interrupted by a crash is drawn afresh; since a long first draw is more likely to be in flight and discarded, the samples kept for calls running at a crash lean short as a whole, by at most the share of retried calls in total variation (\S\ref{sec:concurrency}). We measured that share, 0.59\% of generations under manager kills and 0.67--3.1\% under replica deaths, not the lean (Appendix~\ref{app:results}). Third, the conditions separate the alternatives of \S\ref{sec:bg-random}: returning the one stored sample, or a seed computed from the inputs alone, reads one address twice and violates (C1); choosing a stored sample by its value, or numbering at completion, whose time depends on the sample, violates (C2$'$).

\paragraph{Seeds and density ratios.}
\label{app:remarks}
A program that branches on latency, through timeouts, hedged requests or time budgets, depends on the store, because a hit returns at once however long its sample took to generate. A seed computed from the inputs and the occurrence is numbering done by hand. Unlike incremental inference and green simulation~\citep{cusumano2018incremental,feng2017green}, which reuse samples whose distribution has changed and correct with density ratios, we reuse a sample only where its distribution is unchanged, so no density ratio is needed and models behind an API qualify. ``No bias'' holds for each run's distribution only; quantities that combine runs are the subject of Proposition~\ref{prop:identity}.

\subsection{How \sysname{} Meets (C2)}
\label{app:c2}

For a static graph, numbers follow the canonical order of instance names (\S\ref{sec:static}), which is a function of the history, so (C2) holds with no scheduling randomness. In dynamic execution, numbers follow the order in which requests reach the manager (\S\ref{sec:groups}), a function of the history and of timing. Timing can carry information about the store through latency: a hit returns at once and a miss takes as long as its generation, so the latency of an earlier call can reveal whether another run of the group has read an address, and through that run's behaviour, something about samples that $u$ has not read. (C2) therefore holds without further assumption when $u$'s occurrences of a request reach the manager in an order fixed by its program, that is, one after another along a data dependence or together in one batch. When identical requests come from calls whose start depends on the latency of earlier calls, (C2) is an assumption: that this latency carries no information about samples $u$ has not read. What is at stake is which of these calls receives which of their samples, not how many samples they draw. Remark~(i) of \S\ref{sec:soundness} is to be read with this condition. Numbering at completion couples order and value directly. The test of \S\ref{sec:q1} compares each of the four samples of a request with $n=4$ with native sampling; it detects numbering at completion when ranks are reassigned by completion time, and found no significant deviation under arrival order (Appendix~\ref{app:res-q1}). Because the four samples belong to one request, the test does not probe the latency channel.

\subsection{\texorpdfstring{Proof of Proposition~\ref{prop:identity}}{Proof of Proposition \getrefnumber{prop:identity}}}
\label{app:proof-identity}

All variances and covariances are conditional on the programs and cases. We take (C2) to hold jointly: one $Z$, independent of all samples, such that each run's next pair is a function of its own history and $Z$. Given $Z$, each run's schedule is a function of its history, so Lemma~\ref{lem:invariant} holds conditionally on $Z$, and given $Z$ each run's instance values have the law of fresh sampling, which does not depend on $Z$.

\emph{The identity.} Expanding, $\mathrm{Var}(T)=\sum_u w_u^2\,\mathrm{Var}(h(Y_u))+\sum_{u\neq v}w_uw_v\,\mathrm{Cov}(h(Y_u),h(Y_v))$. By Proposition~\ref{prop:soundness}, each variance is the same with and without sharing. With independent sampling, every run in its own group, $Y_u$ and $Y_v$ are independent for $u\neq v$: given $Z$, they are functions of disjoint sets of samples, deterministic entries and independent uncached draws, and their conditional laws do not depend on $Z$. All covariances then vanish, which gives the identity.

\emph{Covariances between groups.} If $g(u)\neq g(v)$, the same argument applies with sharing switched on, because $u$ and $v$ read no common address, and so $\mathrm{Cov}(h(Y_u),h(Y_v))=0$. More generally, repeat the induction of Lemma~\ref{lem:invariant} on the merged sequence of $u$'s and $v$'s reads: a read of an address that the other run has already read returns a value fixed by the merged history and leaves the law of the unread samples unchanged, and every other read is a fresh draw given both histories. If $u$ and $v$ read no common address, every read is such a read, the joint law is the product of the two fresh laws, and $Y_u$ and $Y_v$ are independent; a covariance can arise only through addresses both read. Deterministic cached entries are shared across groups but are functions of their inputs, so they create no covariance.

\emph{Sign for compared outputs.} The samples at distinct addresses are independent, so if $h(Y_u)$ and $h(Y_v)$ are both nondecreasing, or both nonincreasing, functions of the shared samples for some order on each sample space, and otherwise depend on independent randomness, the Harris--FKG inequality~\citep{fortuin1971fkg} gives a nonnegative covariance. The condition is sufficient, not necessary; without it the sign can go either way. In 34\% and 39\% of the optimizers' decisions, the variance estimated from a few replays was higher with sharing, fewer than chance alone gives (\S\ref{sec:q3}).

\subsection{\texorpdfstring{Proof of Proposition~\ref{prop:representation}}{Proof of Proposition \getrefnumber{prop:representation}}}
\label{app:proof-representation}

Consider a terminating workflow on one case: a finite execution that interacts with model endpoints, tools, its random number generator, the clock and external systems, and computes deterministically in between. We construct a growing DAG in three steps.
\begin{enumerate}\setlength{\itemsep}{1pt}
\item Each interaction with a source of nondeterminism, whether a model call, a draw of the program's own random numbers, a read of the clock or of a latency, or an exchange with an external system, becomes an instance of a registered node whose inputs are the values the interaction depends on. A catch-all node whose attribute is code, declared random and uncached, covers any interaction without a more specific node.
\item Data that flows between interactions, including data passed through memory, files or global variables, becomes explicit inputs, that is, edges. The deterministic computation in between decides which interaction comes next and with which inputs; it is a function of the case and of the values read, which is the creation rule of \S\ref{sec:model}.
\item The happens-before relation among interactions~\citep{lamport1978time} is a partial order, so the instances and edges form a DAG. It grows as the run executes and is finite because the run terminates.
\end{enumerate}
If every node is declared uncached, each instance performs the same interaction on the same inputs as the original execution, so the run has exactly the original law. Declaring a node cached changes no run's law, by Proposition~\ref{prop:soundness}, provided the node meets the contract and the run's numbering meets (C2) (\S\ref{app:c2}); nodes that cannot, such as those with side effects or undeclared external state, stay uncached. A program that branches on latency records it as a node output, for example parallel calls followed by a deterministic node that picks the first; caching such calls returns the recorded latency, which is valid only if latency is stationary (\S\ref{sec:limits}). Interception performs this construction at run time. The proposition says nothing about how much can be reused; that depends on which nodes have inputs worth declaring and caching.

\subsection{Edits and Their Closures}
\label{app:closure}

Let programs $A$ and $B$ differ only on a set $K$ of nodes, in their attributes or revisions. The \emph{closure} of the edit consists of $K$ and its descendants in the final graph, including instances created at run time. Run $A$ and $B$ on one case in one group, let $I=S_A\cap S_B$ be the addresses both read and $\mathcal{F}_I$ the information generated by $I$ and the samples there, and for scalar outputs $Y_A$, $Y_B$ (scores) let $V_X=\mathrm{Var}(Y_X)$ and $t_X=\mathbb{E}\,\mathrm{Var}(Y_X\mid\mathcal{F}_I)/V_X$, the share of $Y_X$'s variance that the shared samples do not explain.

\begin{proposition}[Closures]
\label{prop:closure}
Under the conditions of Proposition~\ref{prop:identity}, with $m_X=\mathbb{E}[Y_X\mid\mathcal{F}_I]$,
\[
\begin{aligned}
\mathrm{Var}_{\mathrm{shared}}(Y_B-Y_A)={}&t_AV_A+t_BV_B+\mathrm{Var}(m_B-m_A)\\
&-2\,\mathbb{E}\,\mathrm{Cov}(Y_A,Y_B\mid\mathcal{F}_I).
\end{aligned}
\]
If the set $I$ does not depend on the samples, the last term vanishes, and the variance ratio to independent runs is at least $(t_AV_A+t_BV_B)/(V_A+V_B)$, with equality when $m_B-m_A$ is constant. If every node outside the closure is cached and no request in the closure equals a request issued outside it, the expected cost of running $B$ after $A$, relative to running $B$ alone, is at most $q_K$, the expected price of $B$'s closure requests over the expected price of all of $B$'s requests.
\end{proposition}

\begin{proof}
By the law of total variance, $\mathrm{Var}(Y_B-Y_A)=\mathbb{E}\,\mathrm{Var}(Y_B-Y_A\mid\mathcal{F}_I) +\mathrm{Var}(\mathbb{E}[Y_B-Y_A\mid\mathcal{F}_I])$, and the first term expands into the conditional variances, which give $t_AV_A+t_BV_B$, and the conditional covariance. If $I$ does not depend on the samples, then given $\mathcal{F}_I$ the remaining reads of $A$ and $B$ are at addresses the other run never reads, each a fresh draw given both histories (\S\ref{app:proof-identity}), so $Y_A$ and $Y_B$ are conditionally independent. Independent runs give $V_A+V_B$. For the cost, a node outside the closure has the same inputs in $B$ as in $A$; if it is cached and no closure request takes one of its occurrence numbers, it reads a sample that $A$ paid for, so only closure requests can be new (\S\ref{sec:static}).
\end{proof}

The covariance term need not vanish when $I$ depends on the samples. If an edited node's output decides whether an unchanged request is issued at all, the two runs share that request only when both issue it, and conditioning on that event couples them; a two-node example with Bernoulli outputs gives a variance of $1/2$ where the first three terms give $1/3$. Deterministic nodes make $I$ depend on the samples in practice: the cost bound is strict when such a node maps a changed input to an unchanged output, as when a reworded query retrieves the same passages, because the node's descendants then issue the requests of $A$ and hit, and the same effect enlarges $I$ beyond the addresses outside the closure. A \emph{pick-freeze} pilot estimates $t$ by fixing the samples outside the closure and redrawing the closure, with every descendant reading a new number; it measures the structural share, which the realised share can undercut. A pilot in which descendants read the base sample whenever their request coincides would measure the realised share; we have not tested it.

\paragraph{The closure experiment.} We tested whether the pilot's $t$ predicts the variance ratio, with $t$ fixed from earlier pilot runs before any run with or without sharing. It covers 22 closures, one for each node that the pilot redrew, in seven programs: multi-hop question answering on HoVer~\citep{jiang2020hover} with Qwen3-8B and on HotpotQA~\citep{yang2018hotpotqa} with Qwen3-8B and Llama-3.1-8B, a HoVer verification program with Qwen3-8B, and fan-in and chain programs on MATH~\citep{hendrycks2021math} and GSM8K~\citep{cobbe2021gsm8k} with Qwen2.5-1.5B. Each closure received four edits, a fixed directive sentence prepended to the node's instruction and written without seeing any case or output, for 88 edits. Each program used 100 cases disjoint from the pilot's. ON ran the parent and its edits in six replicates, each its own group; OFF drew six independent runs. The variance ratio $\phi$ is the ON over OFF within-case variance of edit minus parent, pooled over a closure's edits and cases, with 95\% bootstrap intervals over cases. $t$ ordered the closures: the rank correlation between $t$ and $\phi$ was 0.62 ($p=0.0018$; 0.58, $p=0.005$, without the program whose earlier match motivated the test), and that between $t$ times the closure's token share and the measured variance times cost was 0.70 ($p=0.0001$). As a value, $t$ was less accurate: the median of $\phi-t$ was $-0.01$, but 6 of 22 closures (27\%) had an interval for $\phi$ entirely below $t$. Four of the six are query nodes followed by retrieval, where the edits generated only 0.36--0.53 of the tokens of the structural closure, the effect described above. The cost of every closure was at most its token share plus 0.01, and edits scored no differently with and without sharing (mean difference $+0.0008$, standard error 0.0017). Because the analysis uses the structural $t$ and realised sharing depends on the samples, the experiment tests the ordering that Proposition~\ref{prop:closure} suggests, not its bound. The experiment ran on an earlier version of \sysname{}, before the packaging evaluated in \S\ref{sec:eval}.

\section{Implementation Differences from Cache Saver and Mnimi}
\label{app:cachesaver}

Cache Saver and Mnimi number repeats as \sysname{} does, and on a real model Cache Saver and \sysname{} paid within 0.010 of a rerun's cost of each other on six pipeline edits (\S\ref{sec:q1}). This appendix lists the differences in how the rule runs in real programs. Each item says whether it was measured on a real model or on a mock backend. The mock backend is an OpenAI-compatible server, run on CPU only, that labels every generated choice with a fresh identifier, counts what it generates and takes each call's latency from its prompt; each arm had its own server. We used Cache Saver~0.0.6 from PyPI, the package whose source we read, through its documented wrappers. Cache Saver's paper presents a single-process asynchronous library and Mnimi lists concurrency-aware access as future work, so the multi-process, multi-machine and multi-thread items test uses that neither advertises; optimizers, evaluators and concurrent experiments use them routinely. Table~\ref{tab:cachesaver} summarizes the items.

\begin{table*}[t]
\centering
\footnotesize
\caption{Behaviour of Cache Saver~0.0.6 and of \sysname{} where they differ. Real: a real model; mock: the counting mock backend.}
\label{tab:cachesaver}
\vskip 0.1in
\setlength{\tabcolsep}{4pt}
\begin{tabular}{@{}>{\raggedright\arraybackslash}p{0.24\textwidth}>{\raggedright\arraybackslash}p{0.35\textwidth}>{\raggedright\arraybackslash}p{0.24\textwidth}>{\raggedright\arraybackslash}p{0.09\textwidth}@{}}
\toprule
Situation & Cache Saver 0.0.6 & \sysname{} & Backend \\
\midrule
Edit asks for 8 samples, 4 stored & generates 8 & generates 4 & real, mock \\
Temperature-0 request repeated & generates it again & reads the stored value & mock \\
Identical greedy requests merged & sends $n>1$, which vLLM rejects & not merged & real \\
Processes share one cache directory & 3 of 4 jobs crash after paying; lost updates & no crash or loss & real, mock \\
Threads share one client & threads hang & works & mock (Cache Saver) \\
Pipelined calls, no reuse & 2.1--3.1$\times$ the ideal wall time & 1.005$\times$ & mock \\
Process killed with calls in flight & paid generations lost & manager completes them & mock \\
Two client objects, one namespace & read the same samples & one run & mock \\
Two machines, one directory & lock timeouts; database corrupted & no error & real, mock \\
Two machines, store made consistent & one sample for all workers; flights lost at a crash & independent; none lost & mock \\
\bottomrule
\end{tabular}
\end{table*}

\paragraph{Edits that ask for more samples (real model and mock).} When any sample of a request is missing, the released code sends the request with its full $n$; the paper's Algorithm~1 draws only the missing ones, so this is a difference between package and paper, not a design limit. On the mock backend, a run asking for 8 samples after another had drawn 4 generated 8 new samples, 12 in all against the 8 needed. On the synthetic-data pipeline with a real model, the edit that asks for 8 solutions where 4 are stored cost 1.680 cold runs under Cache Saver and 0.851 under \sysname{}, and the edit that adds problems cost 1.050 and 1.002; over the eight edits, Cache Saver paid 1.20 times as much. On the other six edits the two differed by at most 0.010, and the data they produced differed only as independent samples do.

\paragraph{Repeated greedy requests (mock).} Every request reads a list of samples, so a temperature-0 request repeated within a run was generated twice; a deterministic node of \sysname{} is shared globally and generated once. On a real model the repeat would usually return the same text, but it is still paid for. Cache Saver also merges identical requests into one request with $n>1$. vLLM rejects $n>1$ with greedy sampling (HTTP 400), whereas OpenAI's API accepts it, so for every Cache Saver arm our counting proxy split such requests into $n$ requests with $n=1$ (38 requests in the pipeline run).

\paragraph{Processes that share a cache directory (real model and mock).} Cache Saver's stated way to share across runs is one cache directory with one namespace per run.
\begin{itemize}\setlength{\itemsep}{1pt}
\item On the mock backend, 8 processes asking the same 40 prompts at once generated 320 samples, where 40 suffice, and 280, 320 and 280 of their 320 calls raised \texttt{diskcache} timeouts in three repetitions; the calls that returned shared nothing with other processes. With staggered starts, they generated 161--200 samples, and 242--280 of the 320 returned samples differed from what a later reader received as the first sample: each process reads, modifies and writes the stored list, so concurrent updates are lost. In a minimal check, 504 of 1,200 appends from four processes survived. \sysname{} generated 40 samples in each case, with no error.
\item On a real model, four pipeline processes sharing one cache: three crashed in the cache's write after generating their first step, and the 1,440 samples they had paid for, 31\% of the arm's, were not stored. \sysname{}'s four runs completed and paid 1.01 cold runs in all.
\item In the concurrent edits of \S\ref{sec:q5}, the shared directory crashed three of four jobs in both workloads. In the pipeline, 3,192 of the 6,984 samples paid for (46\%) were not stored, counted after the run on a copy of the cache; in the agent, the three jobs died within 2~minutes, before finishing any problem.
\end{itemize}
The crashes are \texttt{diskcache} timeouts on a locked database, raised because the cache is opened without a wait. With one directory per job, nothing is shared (\S\ref{sec:q5}).

\paragraph{Threads that share a client (mock).} Evaluators often share one client across a thread pool. With Cache Saver's synchronous wrapper shared by two threads, one thread hung, and with eight threads, seven hung, waiting inside \texttt{nest\_asyncio}. With one wrapper per thread and a shared directory, 8 threads asking the same 20 prompts generated 160 samples and raised 30 timeouts. \sysname{} intercepts OpenAI's synchronous client used from threads (\S\ref{sec:impl}).

\paragraph{Pipelined calls (mock).} With 64 independent chains of four dependent calls, all distinct, Cache Saver's wall time was 2.11--2.20 times the longest chain's latency with its default batch of one and 2.87--3.06 times with its paper's setting (batches of 300, 2\,s timeout); \sysname{}'s was 1.005--1.006 and a plain client's 1.02--1.03. Cache Saver's batch worker waits for a whole batch before taking the next, which suits throughput on local models and the merging of requests, but delays calls that depend on earlier calls.

\paragraph{Crashes and runs (mock).} A run killed with 40 calls in flight lost them after they were paid, and the next run generated all 40 again; \sysname{}'s manager finished the flights, and the next run generated none. Cache Saver keeps the count of samples a namespace has used in the client object, so two client objects with one namespace in one process read the same samples, and two processes using the default namespace read the same first samples (\S\ref{sec:bg-gaps}).

\paragraph{Two machines (real model and mock).} Two nodes of a cluster ran the jobs, with Cache Saver's directory on its parallel filesystem. Our agents reached one manager through a relay that copies the manager's Unix-socket protocol over TCP without parsing it; \sysname{} is unchanged. Besides Cache Saver as documented and with a directory per job, we ran it with the strongest fix we could add without touching its counters: each request's read, generation and write under a cross-process lock on its key, every database operation under one global lock, and SQLite without write-ahead log or memory map, neither of which is coherent across machines. With per-request locks alone, two machines left the database ``malformed''. On the mock backend (one server, every sample labelled; 5 repetitions with identical results):
\begin{itemize}\setlength{\itemsep}{1pt}
\item 8 workers, 4 per node, each asked 40 prompts once. \sysname{}, with each worker in its own run and no group, generated 320 samples, 8 distinct per prompt. Cache Saver with one namespace, its stated way to draw independent samples, failed 280 of 320 calls on lock timeouts; with the fix it generated 40 samples and every worker read the same one per prompt, since each process counts the namespace's uses from zero.
\item A job asked 40 prompts (3\,s each) and was killed after 1\,s, resumed on the other node, and followed there by a new run. Under \sysname{} the resumed run generated nothing and the new run generated 40 fresh samples; under Cache Saver, with or without the fix, the 40 paid generations were lost and generated again at resume, and a new namespace read those 40 samples.
\item 4 compared jobs, 2 per node, each ran chains of 4 dependent calls over 30 prompts, 24 in common. \sysname{} generated 192 samples, one per distinct request, and every request issued by several jobs read one value; so did Cache Saver with the fix. As documented it failed 90 calls; with a directory per job it generated 480.
\item 5 jobs called a cached tool (0.3\,s of CPU) on 50 inputs, 40 in common, and a random tool on 20 inputs. \sysname{} executed each of the 90 distinct calls once and gave the random tool's draws to the four jobs of one group and different draws to a job in another group. A \texttt{joblib} memoizer on the cluster filesystem executed 153--214 calls (250 with one per job); a fixed seed gave both groups the same draws, and fresh entropy gave no two jobs the same.
\item 2,000 sequential calls reached the manager in 1.18--1.21\,ms (median) from its own node and 1.26--1.30\,ms through the relay from the other.
\end{itemize}
On the real model, the data pipeline's base run and three edits ran as four jobs, two per node, against Qwen3.5-9B and Qwen2.5-Math-1.5B on a third machine reached through ssh tunnels; \sysname{}'s manager ran there too. Tokens relative to no reuse were 0.276 for \sysname{} at once (79\,s), 0.282 one after another (96\,s), 0.284 for Cache Saver with the fix (92\,s) and 0.996 with a directory per job (282\,s, as no reuse). As documented, Cache Saver completed one of four jobs (``database disk image is malformed'' twice, a lock timeout once) and stored 3,182 of the 4,142 samples it paid for. Yield (0.55--0.64) and agreement with reference labels (0.77--0.80) were in the same ranges in every arm, one draw each. Four earlier submissions failed on the infrastructure (descriptor limits of the counting proxy and of the ssh server, connections dropped by vLLM) and are not reported.

\paragraph{Configurations in the evaluation (real model).} For the code-repair agent, the Cache Saver arms cache model calls with Cache Saver and sandbox executions with a separate memo, since Cache Saver caches only model calls. With tests drawn afresh in every run, three edits of a base run (turn limit, attempts, tests) cost 5.09 base runs of sandbox CPU, against 5.50 without reuse and 2.13 under \sysname{}; with the generator seeded by problem and batch, they cost 2.28, and every run read the same tests. Pass rates stayed within 0.025 of \sysname{}'s. In \S\ref{sec:q5}, both arms used a fixed seed for the test generator, which makes edits share their tests, with either one directory for all four jobs or one per job. In the replicated A/B test of \S\ref{sec:q3}, each of 8 pairs had its own cache directory and its own generator seed, which reproduces one group per pair: B's first-turn requests were all served from A's samples, and B given A cost 0.866 of A's tokens and 0.425 of its CPU, against 0.859 and 0.393 with \sysname{}. Rerunning a pair in its own cache made both runs copies, with 0 requests and 0 executions, as one group does in \sysname{}. Prompt B passed 0.882 of problems under Cache Saver and 0.891 under \sysname{} (difference $+0.010$ [0.003, 0.017], a Welch interval over the 8 and 20 pairs), and 29.7\% of B's repair responses reached the 768-token limit under Cache Saver against 28.3\% under \sysname{}; below the limit, their length distributions matched within 0.007 per 64-token bin. Nothing else we could observe differed. Both arms sent the same sampling parameters and messages to one server; turn-0 sharing was identical; the 156 selected programs checked in both arms passed and failed the same asserts; B's repair prompts carried the same feedback (wrong outputs 59.2\% and 59.7\%, exceptions 40.7\% and 40.1\%) at the same depth and length; and \sysname{} retried no generation. Prompt A, which reads the same turn-0 samples, passed 0.877 under Cache Saver and 0.880 under \sysname{}. We then sent 1,800 of B's logged repair prompts, half from each arm, four times through each client to one new server at the same time. Cache Saver minus \sysname{}, paired by prompt, the share of responses reaching the limit differed by $-0.004$ [$-0.015$, $+0.008$], mean length by $-4.8$ tokens [$-10.3$, $+0.7$], and the share whose code passed all three asserts by $+0.005$ [$-0.005$, $+0.015$]. The client path thus does not explain the gap, which we read as chance among the several comparisons of this experiment. Cache Saver also sent 3--7 fewer requests than samples per run, because it merges identical repair requests into one request with $n>1$.

\paragraph{Mnimi (source only).} We read Mnimi's paper and its source at commit f23a35f but did not run it. Its \texttt{Independent} wrapper reads successive samples of a prompt, the same rule; its \texttt{Persistent} wrapper starts its iterators at zero in each new process, so a new process reads the samples of the previous one. The key is a hash of the prompt, stored under a directory named by model alias and temperature; requests carry a single user message, the temperature and $n$. Each sample is a file whose index is the current number of files, written without a lock or an atomic rename. Mnimi composes scopes by decorators, which can express patterns that per-run numbering does not, such as calls that repeat within a loop iteration and are independent across iterations. Using it requires rewriting calls to its \texttt{Model} interface.

\section{Experimental Setup}
\label{app:setup}

\paragraph{Hardware and serving.} Every reported GPU experiment ran on one workstation with four NVIDIA RTX PRO 6000 Blackwell Server Edition GPUs (96\,GB each) and AMD EPYC 9124 processors with 64 hardware threads, shared with other users' jobs. Models were served by vLLM~0.20.2 in bfloat16 (with FP8 weights for the two FP8 checkpoints), one GPU per instance without tensor parallelism; where an experiment needed more throughput, several instances of one model sat behind a load balancer, which changes only speed. Prefix caching was on unless stated, each server start drew a random seed, and no request carried a seed, except those of the coding agent that chose pipeline edits. The engine comparison used SGLang~0.5.11 on the same GPU. Sandboxes ran in bubblewrap with Python 3.12.3, without network access.

\paragraph{Workloads and models.} Table~\ref{tab:workloads} lists the workloads. Model revisions are Qwen3.5-9B at \texttt{c2022362}, Qwen3-8B at \texttt{b968826d}, Qwen2.5-1.5B-Instruct at \texttt{989aa798}, Qwen3-32B-FP8 at \texttt{aa55da1e} and Qwen3.6-35B-A3B-FP8, the coding agent that chose pipeline edits, at \texttt{95a723d0}; for Qwen2.5-Math-1.5B-Instruct and the Llama-3.1-8B of the closure experiment we did not record revisions. Thinking was off for every Qwen3-family model except the Meta-Harness proposer of the DAG-form comparison. The base run and 8 edits of the pipeline (Table~\ref{tab:e2e}) ran on a standalone driver with the same rule, which differed in numbering identical requests from different seeds of one job per arm and in applying the chat template on the client; a re-run of its first 240 seeds through the packaged \sysname{} gave a token ratio of 0.405 against 0.411, with reference agreement differing by $+0.004$ [$-0.014$, $+0.022$]. The closure experiment, the corpus of Table~\ref{tab:repeats}'s last rows and the comparison of DAG and original forms ran on earlier versions of \sysname{}.

\begin{table*}[t]
\centering
\footnotesize
\caption{Workloads. ON runs use the groups shown. Held-out cases never appear in the optimizers' data; MuSiQue's are all two-hop.}
\label{tab:workloads}
\vskip 0.1in
\setlength{\tabcolsep}{4pt}
\begin{tabular}{@{}>{\raggedright\arraybackslash}p{0.21\textwidth}>{\raggedright\arraybackslash}p{0.18\textwidth}>{\raggedright\arraybackslash}p{0.24\textwidth}>{\raggedright\arraybackslash}p{0.14\textwidth}>{\raggedright\arraybackslash}p{0.15\textwidth}@{}}
\toprule
Workload & Models & Runs & Groups (ON) & Quality \\
\midrule
Synthetic-data pipeline: generate, solve 4$\times$ and vote, judge, filter, deduplicate, rewrite & Qwen3.5-9B (generate, judge), Qwen2.5-Math-1.5B-Instruct (solve, rewrite); Qwen3-32B-FP8 for all steps & 22 single-step edits; edits chosen by a coding agent; base and 8 edits, 480 seed problems; real Curator and DataDreamer, 120 & base and its edits in one group & yield, judge pass, agreement with reference labels \\
\addlinespace[2pt]
GEPA on MuSiQue; on HoVer & Qwen3.5-9B; Qwen3-8B & 32 seeds per arm; 24 seeds per arm, twice & slot groups of the run & held-out F1; title recall \\
\addlinespace[2pt]
ProTeGi on MATH & Qwen2.5-1.5B-Instruct & 32 seeds per arm & slot groups of the run & held-out accuracy \\
\addlinespace[2pt]
Code-repair agent, 322 MBPP problems & Qwen3.5-9B & base and 3 edits; 20 A/B pairs; 4 edits at once & edits in one group; one group per A/B pair & pass rate \\
\bottomrule
\end{tabular}
\end{table*}

\paragraph{Sampling.} In the pipeline, generation samples at temperature 0.9 (top-$p$ 0.95, 384 tokens, 4 variants per seed), solving and rewriting at 0.7 (0.95, 1,024 tokens, 4 solutions per variant), and the judge and the reference labels greedily (16 and 6,144 tokens). The optimizers' actors sample at 0.7 with top-$p$ 0.8 and top-$k$ 20 (Qwen3.5-9B with presence penalty 1.5, Qwen2.5-1.5B with repetition penalty 1.1); the proposer is Qwen3.5-9B, at the server's default sampling for GEPA's reflection (up to 4,096 tokens) and at temperature 0.7 for ProTeGi's prompts (up to 1,024 tokens). The code-repair agent samples at 0.8 (top-$p$ 0.95, 768 tokens).

\paragraph{Data.} Held-out cases are further rows of each dataset's training split, built to exclude the optimizers' rows and, for MuSiQue, their questions, sub-questions and paragraphs, and for HoVer, their claims and source questions; for these workloads no test or validation split was read. The DAG-form comparison used the LawBench sets of the Meta-Harness reference (200 training and 50 validation rows) and 300 further rows, of which 200 gave the held-out scores and 100 served for debugging.
\begin{itemize}\setlength{\itemsep}{1pt}
\item \emph{Pipeline:} seeds are MATH~\citep{hendrycks2021math} training problems of at most 1,200 characters in a hashed order (480 for the base run, fewer in some experiments); the dataset check uses GSM8K~\citep{cobbe2021gsm8k} training problems.
\item \emph{MuSiQue}~\citep{trivedi2022musique}: the optimizers see 200 answerable training questions (109, 75 and 16 with two, three and four hops); GEPA splits them 100/100. No independent three- or four-hop question remained, so the 300 held-out questions are two-hop and easier.
\item \emph{MATH} for ProTeGi: 300 problems of levels 3--5; 300 held-out problems of the same levels.
\item \emph{HoVer}~\citep{jiang2020hover}: 300 three-hop claims, split 100/200 by GEPA; the 300 held-out claims are four-hop, because the three-hop pool was exhausted. Retrieval is BM25 over 5.23 million abstracts of the 2017 Wikipedia.
\item \emph{MBPP}~\citep{austin2021mbpp}: of 374 training problems, 322 remain after excluding three with an unusual assert form and 49 whose inputs the test generator could not mutate validly. Concurrency experiments use the first 100 in a hashed order.
\end{itemize}

\paragraph{Optimizers.} GEPA is the upstream implementation at commit \texttt{15ee314f} with its defaults (Pareto selection, round-robin components, minibatches of 3, strict-improvement acceptance, no merge) and a budget of 2,000 metric calls; seeds 1001--1032 on MuSiQue and 3001--3024 on HoVer. ProTeGi is our reimplementation of the reference code with its defaults (6 rounds, beam 4, minibatch 64, 4 gradients, UCB selection with 8 rounds of 8 prompts on 32 samples); seeds 2001--2032. ON and OFF use the same seeds. A run's slot groups are named \texttt{<run>.slot-<s>}: on each case, an evaluation reads the smallest slot its program has not read on that case, and the programs compared in one decision (GEPA's parent and child on a minibatch, a ProTeGi selection round) share a slot when it is new to all of them. OFF runs every evaluation in a new group, so every sample is drawn afresh. Neither arm shares across runs. Held-out scores average 8 readings of the starting program and 2 (GEPA) or 4 (ProTeGi) of each final program, each in a new group. Runs interrupted by a failed proposer call were re-run with the same seed. The DSPy comparison used the cache class of DSPy~3.4.0, one per run, in front of the same GEPA.

\paragraph{Code-repair agent.} For each problem the agent draws $K=50$ random tests from a registered test generator, a random cached tool that mutates, by type, the arguments of MBPP's three asserts in batches of 10, and makes 4 attempts of up to 3 turns; the attempt passing most tests wins, ties broken by a hash of the code. Each test runs in a forked process limited to 2\,s of CPU, 1\,GiB of memory and 10\,s of wall time. The first of MBPP's three asserts is shown to the agent as an example of the function's signature; the exact inputs of the other two are excluded from the random tests, and feedback never reports pass counts. The \emph{pass rate} is the share of problems whose selected code passes all three asserts. The three edits raise the turn limit to 5, the attempts to 8 and the tests to 100. The two prompts of the A/B test differ only in the repair instruction: A asks for the corrected code alone, B for a one- or two-sentence explanation of the bug first. The runs of Table~\ref{tab:e2e} used 40 sandbox slots; the concurrent runs shared 24. Figure~\ref{fig:code} shows how the agent registers its nodes and runs an A/B pair.

\begin{figure}[t]
\begin{lstlisting}[style=code]
sto, det = 'stochastic', 'deterministic'
s.register_llm('coder', cache=True, randomness=sto,
               pin=SAMPLING)

@s.tool(cache=True, randomness=sto)
def gen_batch(task, size, rng): ...  # seeded by address

@s.tool(cache=True, randomness=det)
def ref_exec(ref_code, inputs, limits): ...

@s.tool(cache=True, randomness=det)
def cand_exec(code, inputs, limits): ...

pair = s.group()             # one group per A/B pair
for prompt in (A, B):
    async with s.run(pair):  # one run per prompt
        await agent(problems, prompt)
\end{lstlisting}
\caption{Registration of the code-repair agent's nodes (Figure~\ref{fig:example}a), simplified: the final check on MBPP's assertions is omitted, and each A/B pair runs in its own group.}
\label{fig:code}
\end{figure}

\paragraph{Cost measures.} Tokens are the completion tokens of generated calls, from \sysname{}'s ledger or a counting proxy. \emph{Priced} cost, used for the optimizers, is the GPU time of the task model's (the actor's) calls in A100 GPU-seconds, from a price model per served model fitted on calibration runs on A100 GPUs before the experiments; it is a fixed price list and does not measure the GPU that served a call: a call with $P$ prompt tokens, of which $P_c$ were prefix-cache hits, and $C$ completion tokens costs $g+a(P-P_c)+a_cP_c+bC+dPC$ GPU-seconds. The proposer's calls are not reduced by reuse (ON over OFF 1.02 [0.94, 1.10] for ProTeGi and 1.21 [1.09, 1.34] for GEPA on MuSiQue); with them, GEPA on MuSiQue costs 0.71 instead of 0.686. Sandbox CPU is user plus system time of the executions, from the process accounting of each sandbox; hits never reach a sandbox. GPU time in the prefix caching and pipeline checks is the SM-seconds of our own server processes. For the pipeline, ratios divide the summed cost of the edits with reuse, each counting only calls the base run had not paid, by their summed cost without reuse; for the agent, each edit's cost is first divided by its arm's cold base run, and the ratio is that of the summed quotients. For the 22 single-step edits and the agent-chosen edits, the cost without reuse is the total of all calls of the run with reuse, which executed runs matched within $-0.4\%$ and $+0.8\%$ on average. An unchanged rerun is reported separately. For the price conversion of \S\ref{sec:q6}, every generated call is priced as if sent to GPT-5.4 mini (USD 0.75, 0.075 and 4.50 per million input, cached input and output tokens), Claude Haiku 4.5 (1.00, 0.10, 5.00) or Gemini 3.8 Flash (0.75, 0.075, 3.75), at list prices fetched on 2026-10-10, before the analysis, with cached input counted from the engine's prefix-cache hits where it reported them and without Anthropic's cache-write surcharge.

\paragraph{Quality measures.} Pipeline: \emph{yield} is the share of generated variants that survive to the final set; \emph{judge pass} the share of variants the judge scores at or above the threshold; \emph{agreement} the share of final items whose most frequent answer equals a greedy reference answer of Qwen3.5-9B with up to 6,144 tokens, excluding items whose reference was truncated (9.4\%). Optimizers: answer F1 against MuSiQue's answers and aliases, answer equivalence after normalization for MATH, and recall of the gold titles among the first five titles for HoVer.

\paragraph{Statistics.} Optimizer costs are geometric means of per-run costs with Welch intervals on the logarithms. Their quality is compared by a two one-sided test of the final held-out scores with margin $\pm0.02$ (equivalent if the 90\% interval lies inside it); the retention ratio $\rho$ of lifts over the starting program has a 95\% percentile bootstrap over final programs. Pipeline quality differences have 95\% seed-cluster bootstrap intervals. The code-repair pass-rate interval is a paired $t$-interval over the 322 problems of each problem's mean ON $-$ OFF difference across the four runs (a bootstrap over problems gives [$-0.035$, $+0.002$]). Ratios measured in blocks (cold start, two to eight jobs at once, the interleaved overhead runs, the equal-cap replay) are geometric means of per-block ratios with $t$-intervals on the logarithms; the concurrent-edit runs of \S\ref{sec:q5} are one run per arm, and edit-to-result latency uses a bootstrap over blocks. Holm correction is applied to the distribution and independence tests of \S\ref{sec:q1}; per-configuration intervals elsewhere are descriptive and uncorrected.

\paragraph{Limits of the HoVer re-run.} The re-run used the same seeds as the first HoVer run. Its arms ran concurrently with a third arm on saturated servers, so wall times are not compared, and cost ratios rely on cost not depending on load.

\section{Supplementary Results}
\label{app:results}

This appendix gives the details behind results that the main text states briefly, in the order of the main text.

\subsection{\texorpdfstring{Repeated Work and Existing Reuse Rules (\S\ref{sec:background})}{Repeated Work and Existing Reuse Rules (Section \getrefnumber{sec:background})}}
\label{app:res-bg}

\begin{table}[t]
\centering
\small
\caption{How much reruns repeat: the share of completion tokens (sandbox CPU or model calls where marked) that is repeated work, a request executed by an earlier program or run; the optimizer rows count only repeats within each run. GEPA runs on MuSiQue~\citep{trivedi2022musique}, ProTeGi on MATH~\citep{hendrycks2021math}. $^\dagger$Lower bound: one minus the cost with \sysname{} relative to no reuse (\S\ref{sec:q2}), which reuses only repeated work.}
\label{tab:repeats}
\vskip 0.1in
\begin{tabular}{@{}llr@{}}
\toprule
Workload & Reruns & Repeated \\
\midrule
GEPA & 32 optimization runs & 0.42 \\
ProTeGi & 32 optimization runs & 0.65 \\
Data pipeline & 22 single-step edits & ${\ge}0.61^\dagger$ \\
 & edits chosen by an agent & ${\ge}0.51^\dagger$ \\
 & 8 edits of a base run & ${\ge}0.59^\dagger$ \\
Code repair & 3 edits of a base run & ${\ge}0.66^\dagger$ \\
 & \quad sandbox CPU & ${\ge}0.61^\dagger$ \\
Experiment jobs & same input, calls & 0.22 \\
(558k calls) & different inputs, calls & 0.00 \\
\bottomrule
\end{tabular}
\end{table}

\paragraph{Measuring repeated work (Table~\ref{tab:repeats}).} For the optimizers we used the 32 runs of each that ran without reuse, in which every call was sampled natively. A call is repeated work if an earlier program evaluation of the same run had already generated the same request (node, inputs, model and sampling parameters) at the same occurrence number; this bounds what a shared store could save. Repeated work was 0.646 of the completion tokens for ProTeGi on MATH (per run 0.58--0.70) and 0.424 for GEPA on MuSiQue (0.26--0.62). Re-evaluating an identical program accounts for 0.031 and 0.005 of the tokens; the rest are requests that an edited program sends unchanged from steps the edit did not touch. The last node of each program, whose input always changes, almost never repeats (0.002 and 0.001). For the pipeline and the agent, the table gives one minus \sysname{}'s measured or estimated cost ratio (Appendix~\ref{app:setup}), a lower bound because \sysname{} reuses only repeated work; these ratios sum the edits.

\paragraph{DSPy's cache in GEPA.} We ran GEPA on HoVer~\citep{jiang2020hover} with DSPy's cache~\citep{khattab2024dspy} in its default settings, one cache directory per run, over 24 seeds. Within each run, 34.2\% of the model calls were answered from the cache, and all 87,532 hits returned a stored sample to an identical repeat: DSPy keys its cache by the full request, and only an optional \texttt{rollout\_id}, which GEPA does not set, tells repeats apart. In GEPA nearly all of these repeats are comparisons, which \sysname{} shares too (\S\ref{sec:q2}), but the cache cannot tell them from votes. At this per-run scope the cache cost 1.055 [0.967, 1.152] of \sysname{}'s cost: the two rules differ only when a program sends the same request again within a run, which \sysname{} answers with a fresh sample and the cache with the stored one, and this happened in 16 of 157,504 calls.

\paragraph{Reuse rules of existing systems, simulated.} We replayed the traces of the pipeline's base run and eight single-step edits (120 seed problems) under four reuse rules, run by run, taking downstream requests from the trace (Table~\ref{tab:sim-rules}). Under exact-match caching, a call is free if its exact request, including the number of samples, was generated before, with one stored response per request. Response buckets return a random one of $N$ stored responses once a request has $N$. Deterministic-only reuse frees a deterministic call whose exact request was generated before and that has no random ancestor in its run. On this pipeline every deterministic step, such as the greedy judge, reads the output of a random generation step, so deterministic-only reuse pays exactly as much as no reuse, by construction. Exact matching is nearly as cheap as \sysname{} here because the pipeline asks for repeats as $n$ samples of one request; it pays a whole request again when $n$ grows (1.74 against 0.86 on the edit that asks for 8 solutions instead of 4), and it collapsed 0.98\% of the random samples. Over the 22 single-step edits, each replayed after the base run, the share of the two runs' tokens that was paid averaged 0.675 (\sysname{}), 0.686 (exact match) and 1.00 (buckets and deterministic-only).

\begin{table}[t]
\centering
\footnotesize
\caption{Reuse rules simulated on the pipeline's base run and eight edits. Share paid: share of all tokens of the nine runs, base included, that is generated. Cost in cold runs of the base, summed over the edits; repeats collapsed as a share of random samples.}
\label{tab:sim-rules}
\vskip 0.1in
\begin{tabular}{@{}lrrr@{}}
\toprule
Rule & Share paid & Cost & Collapsed \\
\midrule
\sysname{} (measured) & 0.465 & 4.22 & 0 \\
Exact match & 0.539 & 5.13 & 0.98\% \\
Response buckets, $N=5$ & 0.895 & 9.05 & 0.15\% \\
Response buckets, $N=20$ & 0.999 & 10.21 & 0.01\% \\
Deterministic only & 1.000 & 10.22 & 0 \\
\bottomrule
\end{tabular}
\end{table}

\paragraph{Repeats across inputs.} Over 557,813 generated calls from our own experiment jobs of 2026-10-06, run on an earlier version of \sysname{} with six models from 1.5B to 70B, some used nowhere else in this paper, 22.3\% of calls (34.6\% of completion tokens) repeated a request that another job had already generated for the same input, mostly replicates that the experiments required to be independent; we count a repeat as avoidable only beyond the largest number of copies inside one job and case. No call (0.0\%) could have been shared across different inputs. Removing the raw input from downstream steps would change this little: 98\% of downstream calls carry more than 200 characters of input-specific upstream text.

\subsection{\texorpdfstring{Correctness (\S\ref{sec:q1})}{Correctness (Section \getrefnumber{sec:q1})}}
\label{app:res-q1}

\paragraph{Differential testing.} The 5,000 random programs (25,046 runs, 273,865 calls, 438,027 draws and 32,701 tool calls) each have 2--6 nodes, each with a randomly drawn declaration, up to three tools (deterministic and cached, random and cached, uncached), 1--4 named groups and new groups, and 2--8 runs of 3--12 steps that mix sequential calls, concurrent batches, $n\in\{1,2,3\}$, group switches and runs nested in another run's group switch. Runs execute over 1--3 client sessions, each a separate connection to the manager, in 1--3 concurrent waves; with probability 0.2 a run's connection is aborted mid-step and the run resumes under the same identity in a new session (5,055 times). An independent reference model assigns every call to a class (global for deterministic cached calls, a group's stream, or a run's fresh draw) and checks seven invariants: isolation of groups, one value per deterministic request, numbering, exactly-once generation, accounting, tools and nested runs. No program violated any, and the number of generations equalled the number of distinct addresses read, crashes included. In 1,000 further trials, a declared static graph and agent code issuing the same requests, run in both orders in one group, read the same addresses on all 9,965 calls checked.

\paragraph{Mutation testing.} Each of the 11 mutants re-introduces one plausible bug and was run on 500 programs (Table~\ref{tab:mutants}); every mutant was detected within its first five programs.

\begin{table}[t]
\centering
\footnotesize
\caption{Seeded faults and the number of the 500 programs that detected each. $^\star$Faults that only a node model can make.}
\label{tab:mutants}
\vskip 0.1in
\begin{tabular}{@{}>{\raggedright\arraybackslash}p{0.78\columnwidth}r@{}}
\toprule
Fault & Detected \\
\midrule
Claims kept per group instead of per run & 498 \\
Groups ignored: all runs share one stream & 368 \\
$^\star$Deterministic cached value copied per group & 327 \\
$^\star$Uncached calls shared within their group & 322 \\
A resumed run does not re-read its claims & 316 \\
Double counting in per-run accounting & 285 \\
A group switch leaks into a nested run & 190 \\
The $n$ choices of a call come from one draw & 500 \\
The node name enters the key & 317 \\
$^\star$A random tool's seed ignores the occurrence number & 69 \\
A tool hands out a shared mutable object & 148 \\
\bottomrule
\end{tabular}
\end{table}

\paragraph{Sampling distribution on a real model.} Qwen3.5-9B on vLLM~0.20.2 served three interleaved arms in blocks of 250 requests: native calls through the OpenAI client, \sysname{} with an uncached node, and \sysname{} with one new group per replicate, in which run A asked with $n=4$ (occurrences 1--4 in arrival order) and run B, in the same group, asked again and hit. Five prompts covered a random digit, a random fruit, six coin flips, the opening sentence of a story (96 tokens at most) and eight MATH training problems; 64,032 samples in all. None of the 24 comparisons of occurrence $j$ with native sampling was significant after Holm correction (smallest adjusted $p=0.61$; the smallest raw $p$, 0.025, was occurrence 2 of the story prompt, 29.6 against 28.9 tokens), and none of 12 tests of independence between occurrences 1 and 2, or 3 and 4, was (every raw $p\geq 0.12$). All 16,016 of B's samples were byte-identical to A's. Numbering at completion instead of arrival made the first of four samples of the story prompt 24.9 tokens long on average, against 28.9 natively ($p=0.0001$, the smallest a 10,000-permutation test can give), and changed the MATH responses' length ($p=0.0006$).

\paragraph{Fault injection.} Table~\ref{tab:faults} lists the faults. A killed manager loses the generations in flight, 297 over 50 trials and at most 14 in one, but never a delivered sample: every delivered sample was in the store, byte for byte, and no address held two samples.

\begin{table}[t]
\centering
\footnotesize
\caption{Fault injection. No trial failed.}
\label{tab:faults}
\vskip 0.1in
\setlength{\tabcolsep}{3pt}
\begin{tabular}{@{}>{\raggedright\arraybackslash}p{0.45\columnwidth}r>{\raggedright\arraybackslash}p{0.40\columnwidth}@{}}
\toprule
Fault & Trials & Outcome \\
\midrule
Agent killed, resumed in a new process & 100 & 30 mid-run; no generation wasted \\
Manager killed under 4 agents, restarted & 50 & 297 in-flight generations lost, $\leq$14 per trial \\
One of two mock replicas killed & 20 & 0.67\% of calls retried \\
HTTP 503 at 5\% or 20\%, 2\% dropped & 20 & all retried \\
Calls cancelled in flight & 50 & flights stored; rerun hits all \\
One of two vLLM replicas killed & 3 & 2.3--3.1\% of calls retried \\
\bottomrule
\end{tabular}
\end{table}

\paragraph{Retries and length.} A crash forces the calls in flight to be drawn again: 0.59\% of generations under manager kills (297 of 50,203), and 0.67\% of calls with mock replicas and 2.3--3.1\% with real ones, where a replica died with 64 long generations in flight. A long first draw is more likely to be in flight and discarded, so the samples kept for calls running at a crash lean short as a whole, by at most that share in total variation (\S\ref{sec:concurrency}); we measured the share, not the lean. Outside crashes, retries follow connection failures and server errors, which do not depend on outputs, and a 1,800\,s timeout, which would; in the 32B check, run under another user's load, no call through \sysname{} reached it.

\subsection{\texorpdfstring{End-to-End Results (\S\ref{sec:q2})}{End-to-End Results (Section \getrefnumber{sec:q2})}}
\label{app:res-q2}

\paragraph{Edit-to-result latency.} Six blocks of 24 seed problems each ran a cold base run and then eight edits: the judge, rewrite, solve and generation prompts, the filter thresholds, 1.2 times the seed problems, and 8 instead of 4 variants or solutions. Each edit ran with reuse in the block's group and without reuse in a new group, back to back, with both servers' prefix caches reset before every run; the ratio is the geometric mean of the 48 pairs' wall-time ratios with a block bootstrap. The median times from edit to result were 10.0\,s with reuse and 21.4\,s without. Edits whose closure ends early (judge, filter, rewrite) returned in 1--4\,s instead of about 19\,s, and an edit to the generation prompt saved nothing.

\paragraph{Real Curator and DataDreamer.} On the base run and 8 edits over 120 seed problems, \sysname{} paid 0.569 of the tokens of the real Curator~\citep{curator2026} and 0.700 of those of the real DataDreamer~\citep{patel2024datadreamer}, which cache whole steps and requests; quality differences lay in the same ranges as for the 8 edits in Table~\ref{tab:e2e}.

\paragraph{Every step on 32B.} With every pipeline step on Qwen3-32B-FP8 on one GPU (60 seed problems), \sysname{} generated 0.391 of the tokens of running without reuse over seven edits, against 0.406 for the configuration with Qwen3.5-9B and Qwen2.5-Math-1.5B over the same edits (its cost without reuse simulated); per edit, \sysname{}'s cost on 32B was within 0.052 cold runs of its cost there. Yield and judge pass differed by $+0.013$ and $+0.001$ over the eight runs both arms completed (the base run and seven edits; the eighth edit ran only with reuse), and an unchanged rerun generated nothing. Under another user's load, the client of the arm without reuse re-sent 1,052 requests after a 1,800\,s timeout; the ratio counts each request once.

\paragraph{GEPA on HoVer.} The held-out score of ON minus OFF was $+0.016$ [$+0.002$, $+0.030$] in the first run and $+0.007$ [$-0.012$, $+0.027$] in the re-run with the same seeds (90\% intervals). The re-run's priced cost was 0.645 [0.599, 0.696] of no reuse, against 0.632 [0.591, 0.676] in the first run (Table~\ref{tab:e2e}).

\paragraph{A DAG form showed no quality cost.} To check that writing a program as a DAG of registered nodes loses nothing, we ran GEPA, MIPROv2~\citep{opsahlong2024mipro} and Meta-Harness~\citep{lee2026metaharness} in their original form and in a DAG form, both without caching, on LawBench charge prediction~\citep{fei2023lawbench} with Qwen3.5-9B as actor and proposer, on an earlier version of \sysname{}; final scores are on 200 held-out cases. Final held-out F1 differed (DAG minus original, 95\% bootstrap intervals) by $+0.001$ [$-0.028$, $+0.031$] (GEPA, 10 seeds per arm), $+0.011$ [$-0.013$, $+0.037$] (MIPROv2, 10 seeds) and $+0.006$ [$-0.025$, $+0.035$] (Meta-Harness, 5 runs). Neither form improved on the starting program in this setting, so the test detected no quality difference (all intervals within $\pm0.04$), not equal improvement.

\subsection{\texorpdfstring{Statistics (\S\ref{sec:q3})}{Statistics (Section \getrefnumber{sec:q3})}}
\label{app:res-q3}

\paragraph{Replays of logged comparisons.} We replayed the first three runs of each optimizer cell (GEPA on MuSiQue, ProTeGi on MATH) 6 and 4 times with sharing, each replay in its own slot groups, and as often without, a new group for every evaluation. The decisions are the optimizers' own logged comparisons, GEPA's minibatch and validation comparisons and ProTeGi's selection pairs, and the statistic is the candidate's score minus its competitor's (Table~\ref{tab:replays}).

\begin{table}[t]
\centering
\footnotesize
\caption{Replays of logged comparisons, sharing against no sharing. $r$: correlation across replays between a candidate's score and its competitor's, median and quartiles.}
\label{tab:replays}
\vskip 0.1in
\setlength{\tabcolsep}{3pt}
\begin{tabular}{@{}>{\raggedright\arraybackslash}p{0.44\columnwidth}>{\raggedright\arraybackslash}p{0.25\columnwidth}>{\raggedright\arraybackslash}p{0.25\columnwidth}@{}}
\toprule
 & GEPA & ProTeGi \\
\midrule
Decisions & 202 & 4,032 \\
$r$, sharing & 0.31 ($-0.09$, 0.73) & 0.30 ($-0.31$, 0.73) \\
$r$, no sharing & 0.00 ($-0.41$, 0.34) & 0.00 ($-0.50$, 0.49) \\
Variance ratio & 0.683 & 0.762 \\
Cost ratio & 0.656 & 0.422 \\
Variance $\times$ cost & 0.448 [0.375, 0.533] & 0.321 [0.309, 0.334] \\
Variance rose & 34\% & 39\% \\
\quad labels permuted & 49\% [42, 56] & 49\% [47, 50] \\
Wrong sign, equal cost$^{a}$ & 0.267 vs 0.332 & 0.232 vs 0.291 \\
\bottomrule
\end{tabular}
\end{table}

The variance ratio sums each decision's variance across replays; the cost ratio is that of priced GPU time; intervals bootstrap over decisions. At equal cost, a decision's sign was wrong less often with sharing ($^{a}$for ProTeGi, means of two shared replays, at 0.84 of the cost of one without); a single shared replay, at 0.66 and 0.42 of the cost, erred about as often as one without (0.312 against 0.332; 0.304 against 0.291). The share of decisions whose variance rose is below the share obtained by permuting the two labels within each decision, which is what so few replays produce by chance. Medians of $r$ use the decisions where it is defined (162 and 3,991 with sharing, 164 and 3,971 without).

\paragraph{Averages in Cache Saver's tree-of-thought benchmark.} We ran Cache Saver's own Game of 24 code (tree-of-thought breadth-first search; 50 puzzles; Qwen3.5-9B; Cache Saver~0.0.6, with the script's separate cache of state values, which ignores namespaces, turned off) 40 times with one namespace for all puzzles and 40 times with one namespace per puzzle, the released setting, each replicate a new process with an empty cache. With a namespace per puzzle, 39.7\% of samples were served across puzzles and generation fell to 0.67 of the tokens. The ratio of the across-replicate variances of accuracy, the design effect, was 0.92 [0.49, 1.75] (F test of an increase, $p=0.60$); independence-based intervals covered the mean in 36 of 40 replicates with one namespace and 37 of 40 with one per puzzle, and the means agreed (difference $+0.011$ [$-0.009$, $+0.031$]). The shared samples were mostly generic late states, while early, puzzle-specific steps decide success.

\paragraph{Averages of code-repair runs that share one cache.} Prompts A and B of the replicated A/B test ran on Cache Saver in two arms: 4 blocks of 5 replicate pairs, each block in one cache directory with a namespace per run (Cache Saver's documented use), and 12 pairs with a directory per pair. Tests were seeded per pair in both, so the arms differ only in whether pairs share model samples; in a block, every pair after the first read the first pair's first-turn code. Mean pass rates agreed (A: 0.8815 against 0.8791; B: 0.8939 against 0.8923). The correlation between runs of a block, one minus the ratio of their within-block per-problem variance to that of independent runs, was 0.164 [0.020, 0.292] for A, 0.134 for B and 0.133 for B minus A (bootstrap over the 322 problems), a design effect of 1.66 for five runs and 2.48 for ten. From these variance components, a nominal 95\% paired interval for B minus A covers 0.936, 0.912 and 0.851 of the time with 3, 5 and 10 pairs that share, against 0.95 without. Five shared runs of prompt A solved 0.929 of problems as the best of five by cross-testing on their pooled tests, and 0.936 with at least one success, against 0.932 and 0.941 for independent runs, at 0.65 of their tokens and the same sandbox CPU.

\paragraph{Optimizer seeds that share one group.} GEPA on HoVer ran 24 seeds in one group, against 24 with one set of slot groups per run (the runs behind the DSPy-cache comparison of \S\ref{sec:q2}); sharing across seeds cost 0.858 [0.783, 0.943] of per-run groups. The seeds' held-out scores spread as much (variance ratio 1.56 [0.67, 3.95]), their finals agreed row by row as often as finals in separate groups run the same night ($+0.004$ [$-0.016$, $+0.026$]), no two finals were identical, and the best of 2, 4 or 8 seeds by validation score was not worse. Only identical requests are shared, mostly the starting program's first evaluation; the seeds' minibatches and proposals differ, so the searches separate.

\paragraph{Children scored on the samples their proposer saw.} In GEPA, a child is compared with its parent on the parent's minibatch and slot group, so it re-reads the samples its proposer reflected on. Over 153 such decisions in three MuSiQue runs, each replayed 6 times in fresh slot groups, the live difference exceeded the replays' by $+0.032$, all of it on the parent's side: GEPA proposes only when the parent's minibatch is not all correct, so the live parent score is selected low. Applying the same selection to the replays and subtracting gives $-0.002$ [$-0.033$, $+0.030$], and $+0.004$ [$-0.036$, $+0.041$] for the 74 children that changed the answer module and so re-read the upstream module's samples (bootstrap over decisions).

\paragraph{Runs pooled within one group.} When an edited pipeline run shares a group with its base run and their outputs are pooled, the edited run re-adds the base's items: 83--100\% of its final items were already among the base run's, depending on the edit, and 80--100\% with whole-step or per-request caches of existing frameworks, against 2--5\% for runs in different groups, the generator's own repeat rate. With replicates meant to be pooled, the second run of a pair reproduced 6.6\% of the first's final items and cost 0.98 of it in two groups, but 100\% at no cost in one group, and also 100\% at no cost under Cache Saver with a fixed seed and two namespaces.

\subsection{\texorpdfstring{Sources of Savings and Forecasts (\S\ref{sec:q4})}{Sources of Savings and Forecasts (Section \getrefnumber{sec:q4})}}
\label{app:res-q4}

\begin{figure}[t]
\centering
\includegraphics{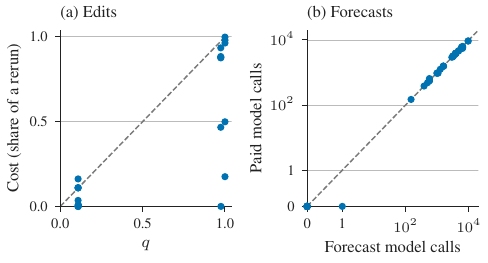}
\caption{(a)~Cost of 22 edits of a synthetic-data pipeline, each changing one node, against $q$, the share of a full run's cost in the edited node and its descendants. Cost is the completion tokens the edited run paid, as a share of rerunning it without reuse. (b)~For 62 runs of agent code, the 22 edits of (a) and 40 edits chosen by a coding agent, the model calls forecast before the run, without calling a model, against those the run paid; symmetric log axes, so that 0 is shown; the point at the origin is 15 runs. Dashed lines: $y=x$.}
\label{fig:q}
\end{figure}

\paragraph{Unregistered example sampling.} We added a step before generation that draws two example problems from a pool of 200 disjoint from the seeds. Registered as a random cached tool, it left the eight edits' cost at 4.20 cold base runs; with a fixed seed in plain code, 4.20; left unregistered with fresh entropy, so that only model calls were reused, 9.39 (2.23 times), and 9.70 under Cache Saver. Every generation request then changed in every run, so even edits to the judge or the filter cost 0.90--0.94 of a cold run (0.93--0.96 under Cache Saver). The fixed seed recovers the savings, but under Cache Saver it also turns a second replicate into a replay of the first (\S\ref{app:res-q3}).

\paragraph{Shared executions and deterministic edits.} In one base run of the code-repair agent, the candidate-execution tool executed 12,260 times, and 870 further calls found an identical execution already running and waited for its result instead of executing. Edits to the pipeline's deterministic code steps (parsing, voting, the two filter thresholds and deduplication) cost 0.000--0.035 of a rerun, because they change only which items reach later steps, and every model call whose inputs are unchanged hits.

\paragraph{Forecasts.} For static graphs, each of 7,170 program evaluations in 30 shared replays of GEPA and ProTeGi was forecast from the store state just before it ran: 91.5\% were exact, the other 610 overestimated and none underestimated; the total overestimate was 1.2\% (322,993 calls predicted, 319,033 generated), and a forecast took about 0.03\,s with no model call. For agent code, 62 runs (22 single-step edits and four sessions of ten steps) were each forecast from the previous run's outputs: rank correlation 0.994 with the calls paid, median error 1.0\%, token ratio within $\pm0.10$ in 94\% of runs, upper bounds in 77\%, and 1.7\,s per forecast.

\subsection{\texorpdfstring{Concurrency (\S\ref{sec:q5})}{Concurrency (Section \getrefnumber{sec:q5})}}
\label{app:res-q5}

\begin{figure}[t]
\centering
\includegraphics{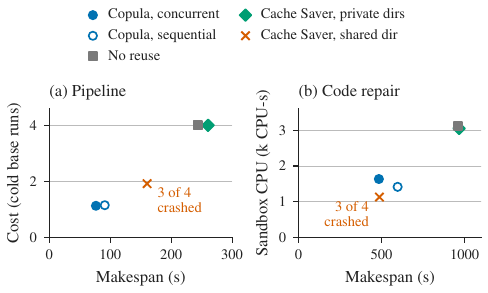}
\caption{Four runs at once against one service: cost against makespan per arm. The sequential arm in (b) ran fewer sandboxes at once on a shared host; at an equal sandbox cap, concurrent runs used 0.973 of its CPU.}
\label{fig:concurrency}
\end{figure}

Figure~\ref{fig:concurrency} and Table~\ref{tab:conc-arms} give every arm of the concurrent-edit runs. The pipeline ran a base run and three edits (judge, rewrite, filter; 120 seed problems) and the code-repair agent a base run and three edits (turn limit 5, 8 attempts, 100 tests) on 100 MBPP problems. All arms share one service; \sysname{}'s concurrent arm runs the four as processes in one group, and its sequential arm runs them one after another in a new group, so it draws its own samples.

\begin{table}[t]
\centering
\footnotesize
\caption{Four runs at once. Pipeline cost in cold base runs of tokens; code-repair cost in sandbox CPU seconds and tokens. Cache Saver's shared directory completed one of four jobs.}
\label{tab:conc-arms}
\vskip 0.1in
\setlength{\tabcolsep}{3pt}
\begin{tabular}{@{}>{\raggedright\arraybackslash}p{0.34\columnwidth}>{\raggedright\arraybackslash}p{0.27\columnwidth}rr@{}}
\toprule
Arm & Cost & Makespan & Pass \\
\midrule
\multicolumn{4}{@{}l}{\emph{Pipeline}} \\
\sysname{}, concurrent & 1.13 & 76.5\,s & \\
\sysname{}, sequential & 1.15 & 91.0\,s & \\
No reuse & 4.02 & 243.3\,s & \\
Cache Saver, private dirs & 4.01 & 260.7\,s & \\
\addlinespace[2pt]
\multicolumn{4}{@{}l}{\emph{Code repair}} \\
\sysname{}, concurrent & 1,635\,s; 549k & 484\,s & 0.850 \\
\sysname{}, sequential & 1,416\,s; 535k & 596\,s & 0.895 \\
No reuse & 3,123\,s; 1,154k & 959\,s & 0.860 \\
Cache Saver, private dirs & 3,053\,s; 1,145k & 966\,s & 0.880 \\
\bottomrule
\end{tabular}
\end{table}

In the code-repair agent, the concurrent arm executed 14,671 programs and repeated none, against 1,594 repeats without reuse and 2,438 with Cache Saver's private directories; 9,903 of its tool calls waited for an execution that another process was running. The sequential arm used less sandbox CPU, but not because it did less work (the concurrent arm's executions and tokens were 1.015 and 1.026 of its own): with one job of 12 problems in flight, it ran about 16 sandboxes at once against 23, at a lower load on a host shared with other users' jobs. To separate concurrency from contention, we replayed the concurrent run's store with every tool result deleted, keeping its 1,963 model samples, so that the same programs ran again under one 24-slot sandbox pool, in six blocks of alternating order. Running the four runs at once used 0.973 [0.963, 0.984] of the sandbox CPU of running them in sequence (0.979 with the manager's CPU) and 1.038 of the wall time; both arms executed the same 14,671 programs with no repeats and had identical pass rates. The concurrent run above used the lease code before leases could expire; in the replay, with the 30\,s expiry active, leases were renewed 2,936--5,453 times per arm and never expired, and no execution was repeated or handed over.

\subsection{\texorpdfstring{Overhead (\S\ref{sec:q6})}{Overhead (Section \getrefnumber{sec:q6})}}
\label{app:res-q6}

Table~\ref{tab:overhead} collects the overhead measurements. Wall time was measured in 18 interleaved triples of a four-step agent (solve, critique, revise and a greedy judge on MATH training problems; 64 agents per arm) on a Qwen3.5-9B server that served no other job, in balanced Latin-square orders with the prefix cache reset before every arm, as geometric means with $t$-intervals of the log ratios. The cold start ran one pipeline job in 12 blocks, every arm through one counting proxy, with a fresh manager and store for every run of \sysname{}; two to eight jobs ran as unshared processes in three blocks per job count. Per-call times come from microbenchmarks without a GPU, with the manager and the agent in separate processes: a hit costs 0.22\,ms for a deterministic and 0.62\,ms for a random request at an empty store and 1.15 and 0.82\,ms at $10^6$ entries; a miss adds 1.7\,ms against a mock server with no latency and 2.5\,ms with 50\,ms latency. The share of a model call's time is the total of client latency minus model time and manager queueing, over the total client latency, for 3,072 calls per arm of an end-to-end run of 256 agents (median overhead 11.4\,ms per call). Manager capacity is that of the dispatch path at 256 to 16,384 queued misses (1,170--2,090 calls per second against a mock model) and of the client miss path, which saturates near 1,000; peak demand is the busiest minute of the optimizer runs. In an optimistic replay that takes a regenerated sample to equal the evicted one, a store bounded at a quarter of the distinct addresses, with least-recently-used eviction, served at most 0.418 of the calls of the 22-edit pipeline trace from the store, against 0.419 unbounded; below one base run plus the current edit, reuse vanishes.

\begin{table}[t]
\centering
\footnotesize
\caption{Overhead. Wall-time ratios are geometric means with 95\% intervals.}
\label{tab:overhead}
\vskip 0.1in
\setlength{\tabcolsep}{4pt}
\begin{tabular}{@{}>{\raggedright\arraybackslash}p{0.50\columnwidth}>{\raggedright\arraybackslash}p{0.44\columnwidth}@{}}
\toprule
Measure & Value \\
\midrule
Interleaved, uncached / direct & 0.992 [0.988, 0.997] \\
\quad cached, fresh group / direct & 1.005 [0.974, 1.038] \\
Cold start$^\ast$ / direct & 0.985 [0.971, 0.999] \\
\quad / Cache Saver & 0.963 [0.946, 0.980] \\
2--8 jobs at once$^\ast$ / direct & 0.985 [0.964, 1.007] \\
Per call: hit; added by a miss & 0.22--0.62; 1.7--2.5\,ms \\
Share of a model call's time & 0.09\% \\
Manager capacity; peak demand & 1,000--2,100; 60 calls/s \\
Store: per sample; largest & 3.0--4.3\,KiB; 1.88\,M, 5.5\,GiB \\
\bottomrule
\end{tabular}

\vspace{2pt}
\parbox{\columnwidth}{\footnotesize $^\ast$Excluding the manager's start-up of 3.0\,s; with it, a cold start takes 76.8\,s against 74.9\,s for direct calls and 76.7\,s for Cache Saver.}
\end{table}

\paragraph{Engines, datasets and prices.} On the same GPU and day, the pipeline's eight edits cost 0.417 of the tokens of no reuse on SGLang~0.5.11 and 0.411 on vLLM~0.20.2. On GSM8K training problems the ratio was 0.418, with reference agreement differing by $-0.004$ [$-0.020$, $+0.014$]. Priced as if every generated call had been sent to GPT-5.4 mini, Claude Haiku 4.5 or Gemini 3.8 Flash, at list prices fetched before the analysis, with cached-input discounts applied where the engine reported prefix-cache hits (Appendix~\ref{app:setup}), \sysname{} cost 0.39--0.71 of no reuse across workloads, and the three providers agreed within 0.015. Dollar ratios exceed token ratios because prompts are billed.

\paragraph{Prefix caching.} We crossed prefix caching in vLLM with \sysname{}, two blocks per cell, and measured the GPU time (SM-seconds) of the serving processes (Table~\ref{tab:prefix}). \sysname{} used less GPU time than no reuse in every block. On the pipeline, combining both was cheapest. On MuSiQue's long prompts, prefix caching saved 10\% without \sysname{} but cost 12\% more with it: with \sysname{}, the prefix cache had no hits, since the repeated requests it would have served were no longer sent. Some providers also bill cache writes at 1.25 to 2 times the input price~\citep{openai2026promptcaching,anthropic2026promptcaching}, so a prefix written but rarely read raises the bill.

\begin{table}[t]
\centering
\footnotesize
\caption{GPU time (SM-seconds) with prefix caching (APC) on or off.}
\label{tab:prefix}
\vskip 0.1in
\setlength{\tabcolsep}{4pt}
\begin{tabular}{@{}lrrrr@{}}
\toprule
 & \multicolumn{2}{c}{No reuse} & \multicolumn{2}{c}{\sysname{}} \\
Workload & APC off & on & off & on \\
\midrule
GEPA program, MuSiQue & 267 & 240 & 152 & 170 \\
Pipeline & 745 & 722 & 340 & 326 \\
\bottomrule
\end{tabular}
\end{table}

\section{Evidence for Table 1}
\label{app:prior}

\begin{table*}[t]
\centering
\small
\caption{Table~\ref{tab:prior} in full. How systems treat a node that is met again: resample (pay again), collapse (return the one stored sample) or numbered (the $k$-th occurrence in a run reads the $k$-th sample). det.: correct only for deterministic nodes. \emph{Run state}: where a run's position in a list of samples is kept. \emph{Identical concurrent calls}: whether identical calls from different processes execute once. n/d: not described. Sources: Prefect, Flyte~\citep{prefect_caching,flyte_caching}; Helium~\citep{wadlom2026helium}; FlowMesh~\citep{shen2025flowmesh}; Temporal~\citep{temporal_durable_execution}; DBOS~\citep{dbos_transact}; Shepherd~\citep{yu2026shepherd}; Inherit-MAS~\citep{wei2026inheritmas}; Incr~\citep{xie2026incr}; DSPy~\citep{khattab2024dspy}; AG2~\citep{wu2023autogen}; Cache Saver~\citep{potamitis2025cachesaver}; Mnimi~\citep{dai2026mnimi}.}
\label{tab:prior-full}
\vskip 0.1in
\begin{tabular}{@{}llllll@{}}
\toprule
 & Random node & Nodes & Run & Identical & Cross-run sharing \\
System & met again & reused & state & concurrent calls & set by \\
\midrule
Prefect, Flyte & collapse or resample & any, det. & --- & once (opt-in) & key \\
Helium & resample & any, det. & --- & within a batch & key \\
FlowMesh & collapse & any, det. & --- & once & key \\
\midrule
Temporal, DBOS & resample$^{a}$ & any & per execution & duplicated$^{b}$ & fork point \\
\midrule
Shepherd & collapse & any, det. & --- & n/d & key \\
Inherit-MAS & collapse$^{c}$ & any, det. & --- & n/d & key \\
Incr & resample or collapse$^{d}$ & any, det. & --- & n/d & key \\
\midrule
DSPy & collapse$^{e}$ & model calls & --- & duplicated & key \\
AG2 & collapse & model calls & --- & duplicated & user scope \\
\midrule
Cache Saver & numbered & model calls & process memory & duplicated & user scope \\
Mnimi & numbered & model calls & process memory & duplicated & user scope \\
\midrule
\textbf{\sysname{}} & \textbf{numbered} & \textbf{any, declared} & \textbf{persistent run} & \textbf{once} & \textbf{use (groups)} \\
\bottomrule
\end{tabular}

\vspace{2pt}
\parbox{\textwidth}{\footnotesize $^{a}$Replayed by position within one execution; reset and fork copy a recorded prefix into a new execution. $^{b}$Only workflow starts with the same caller-chosen identifier are merged. $^{c}$Restricted to temperature~0, since a hit returns the one stored sample. $^{d}$Resample when \texttt{-N} detects use of entropy, clocks or the network; otherwise one stored value. $^{e}$Unless the caller passes a distinct \texttt{rollout\_id} for every repeat.}
\end{table*}

Table~\ref{tab:prior-full} gives Table~\ref{tab:prior} in full. Each cell rests on the system's paper, documentation or source code, which we read; ``n/d'' means that the sources do not describe the behaviour, not that it is absent. The table compares semantics, not savings.

\paragraph{Columns.} \emph{Random node met again}: what happens when a random node meets inputs it has seen: it is sampled again (resample), the stored value is returned (collapse), or the $k$-th occurrence reads the $k$-th sample (numbered). \emph{Nodes reused}: model calls only; any node, correct only when deterministic (any, det.); any node, with random nodes handled by their semantics (any); or any node with a declared randomness (any, declared). \emph{Run state}: where a run's position in a list of samples is kept, if anywhere. \emph{Identical concurrent calls}: whether identical calls from different processes execute once. \emph{Cross-run sharing set by}: what decides whether two runs share, whether equal keys, a scope the user chooses, the point a run is forked from, or the use of the outputs.

\paragraph{Orchestrator task caches.} Prefect's default cache key includes the run, so repeats within a run share one value and runs do not share; its input-only policy shares one value globally. Flyte's documentation asks users to disable caching for non-deterministic functions; with caching on, a key holds one value. Both can serialize identical executions: Prefect through a lock on the cache record, across processes and machines, and Flyte with a serialized cache in which waiters receive the cached result and take over if the executor fails~\citep{prefect_caching, flyte_caching}.

\paragraph{Workflow serving.} Helium excludes sampling at positive temperature from output reuse by design and evaluates with greedy decoding; it eliminates common subgraphs within a batch and reuses deterministic operators across batches through a global cache~\citep{wadlom2026helium}. FlowMesh's operator identity covers the model, its parameters and the upstream inputs, with no occurrence number, and the paper does not discuss sampling, so identical stochastic calls would share one sample; its control plane merges identical operators that become ready at the same time, and it shares by content address across tenants and over time~\citep{shen2025flowmesh}.

\paragraph{Durable execution.} Temporal records each activity result in one execution's history under the execution and a per-type sequence number; inputs are not part of the match, and its documentation lists changed activity inputs among the safe changes. Model calls run as activities whose outputs are replayed, never re-sampled, within the execution, and are shared with another execution only through a reset, which copies a recorded prefix, or an explicit argument. A repeated model call is a new activity and draws afresh, and workflow random numbers come from an execution-seeded generator whose successive draws are independent. Concurrent identical activities in different workflows are not merged; only starts with the same caller-chosen identifier are~\citep{temporal_durable_execution}. Its Deep Agents integration first keyed a result cache by tool and arguments, which returned the first response to a deliberately repeated call; it then keyed by per-run occurrence, which reset at continue-as-new and let a new call read the previous segment's result; it finally retired the cache for new executions~\citep{temporal2026deepagents}. DBOS checkpoints each step's output under the workflow and a step counter and compares only the step's name on replay; two executions share outputs only when one is forked or rewound from a step of the other, and only the workflow as a whole can be deduplicated across concurrent starts~\citep{dbos_transact}. Both engines therefore treat random steps correctly within an execution, which the table credits with ``any'' and ``per execution''; the differences lie across runs.

\paragraph{Incremental re-execution of agents.} Shepherd replays a sub-task's recorded output when its source and inputs hash to a recorded key, one value per key and example; it does not describe cross-process deduplication, leases or crash semantics~\citep{yu2026shepherd}. Its motivation, to keep comparisons free of rerun noise, is the comparison case of \S\ref{sec:design-choice}, but it does not distinguish runs to be compared from runs to be averaged. Inherit-MAS returns the previously observed result on a hit instead of drawing a new sample, and its experiments use temperature zero for this reason; eligible nodes are model nodes without state-changing tools and deterministic read-only operations, keyed by a hash of the full request, and describes no concurrency or crash handling~\citep{wei2026inheritmas}. Incr keys shell commands by their arguments, environment and standard input and tracks file dependencies; with its \texttt{-N} option it stops reusing commands that read entropy, clocks or the network, and without it, a model call behind a command is reused as one stored value~\citep{xie2026incr}.

\paragraph{Framework response caches.} DSPy's response cache returns the stored sample for an identical request, within and across runs, unless the caller passes a distinct \texttt{rollout\_id}; concurrent misses on one key both call the model~\citep{khattab2024dspy}. In our GEPA runs, all 87,532 repeated requests within a run received the stored sample (\S\ref{sec:bg-random}). AG2 returns the same response for an identical request under one \texttt{cache\_seed}, which selects a directory; on a miss the client calls the model and the last writer wins~\citep{wu2023autogen}.

\paragraph{Numbered reuse.} Cache Saver numbers repeats (its \S3.1 and Algorithm~1; our probes in Appendix~\ref{app:cachesaver} confirm it), handles model calls only, keeps the count of used samples in the client object, and generated 320 samples where 40 suffice for 8 processes sharing a cache~\citep{potamitis2025cachesaver}. Mnimi's \texttt{Independent} wrapper reads the $k$-th sample on the $k$-th call, through a single \texttt{Model.sample} interface; its iterators live in the process and restart at zero in a new one, and its files are written without a lock~\citep{dai2026mnimi}. Both leave sharing across runs to the user's choice of namespace, directory or decorator scope.

\paragraph{\sysname{}.} Numbered reads follow Proposition~\ref{prop:soundness}, tested in \S\ref{sec:q1}; nodes declare randomness and caching, and a random tool's seed derives from its address (\S\ref{sec:model}); claims are stored with the samples and re-read on resumption (\S\ref{sec:runs}); random requests run once through single flight and tools through leases, with no repeated execution among 14,671 (\S\ref{sec:q5}); and groups with the defaults of \S\ref{sec:design-choice} decide sharing by use.

\end{document}